\UseRawInputEncoding
\documentclass[
aps,pra,tightenlines,10pt,notitlepage,nofootinbib,twocolumn,superscriptaddress
]{revtex4-2}
\usepackage[english]{babel}
\babelprovide[import=en-GB]{en-GB}
\babelprovide[import=en]{en}
\usepackage{svg}
\usepackage{graphicx} 
\usepackage{amsfonts}
\usepackage{amsmath}
\usepackage{amsthm}
\usepackage{amssymb}
\usepackage[bb=boondox]{mathalfa}
\usepackage{amsmath,epsfig,amssymb}
\usepackage{bbm}
\usepackage{bm}
\usepackage{braket}
\usepackage{mathtools}
\usepackage[T1]{fontenc}

\newtheorem{lemma}{Lemma}
\newtheorem{theorem}{Theorem}

\newtheorem{corollary}{Corollary}
\newtheorem{proposition}{Proposition}

\usepackage{float}
\makeatletter
\let\newfloat\newfloat@ltx
\makeatother
\usepackage{algorithm}
\makeatletter
\renewcommand{\fnum@algorithm}{Algorithm~\thealgorithm}
\makeatother
\usepackage[noend]{algpseudocode}
\makeatletter
\def\BState{\State\hskip-\ALG@thistlm}
\makeatother

\renewcommand{\S}{\mathcal{S}}

\usepackage[colorlinks=true, citecolor=blue, linkcolor=red!80!black,urlcolor=green!80!black,breaklinks=true]{hyperref}

\renewcommand{\H}{\mathcal{H}}

\begin{document}

\title{ASQCI: Accumulated Sample Quantum Configuration Interaction}

\author{Jeremiah Rowland}
\affiliation{Department of Physics and Astronomy, Michigan State University, East Lansing, MI 48824, USA}
\affiliation{Center for Quantum Computing, Science, and Engineering, Michigan State University, East Lansing, MI 48824, USA}
\affiliation{SandboxAQ, Palo Alto, CA, USA}

\author{Mafalda Ram\^oa}
\affiliation{Department of Physics, Virginia Tech, Blacksburg, VA 24061}
\affiliation{Virginia Tech Center for Quantum Information Science and Engineering, Blacksburg, VA 24061}

\author{J. Wayne Mullinax}
\affiliation{KBR, Inc., Intelligent Systems Division, NASA Ames Research Center, Moffett Field, CA 94035, USA}

\author{Stefan Leichenauer}
\affiliation{SandboxAQ, Palo Alto, CA, USA}

\author{Grant M. Rotskoff}
\affiliation{Department of Chemistry, Stanford University}
\affiliation{Institute for Computational and Mathematical Engineering, Stanford University}

\author{Norm M. Tubman}
\affiliation{Applied Physics Group, NASA Ames Research Center}

\author{Sophia E. Economou}
\affiliation{Department of Physics, Virginia Tech, Blacksburg, VA 24061}
\affiliation{Virginia Tech Center for Quantum Information Science and Engineering, Blacksburg, VA 24061}

\author{Brenda Rubenstein}
\affiliation{Department of Chemistry, Brown University, Providence, RI, USA, 02912}
\affiliation{Department of Physics, Brown University, Providence, RI, USA, 02912}
\affiliation{Data Science Institute, Brown University, Providence, RI, USA, 02912}

\author{Ryan LaRose} \thanks{Corresponding author: \href{rmlarose@msu.edu}{rmlarose@msu.edu}}
\affiliation{Department of Computational Mathematics, Science, and Engineering, Michigan State University, East Lansing, MI 48824, USA}
\affiliation{Department of Electrical and Computer Engineering, Michigan State University, East Lansing, MI 48824, USA}
\affiliation{Department of Physics and Astronomy, Michigan State University, East Lansing, MI 48824, USA}
\affiliation{Center for Quantum Computing, Science, and Engineering, Michigan State University, East Lansing, MI 48824, USA}


\begin{abstract}
    We introduce Accumulated Sample Quantum Configuration Interaction (ASQCI), a hybrid quantum-classical algorithm for ground-state energy estimation.  Building on Quantum Selected Configuration Interaction (QSCI), our algorithm accumulates bitstrings from successive iterations of a depth-increasing variational ansatz, such as ADAPT, and uses them to define the subspace in which the Hamiltonian is classically diagonalized. Unlike Krylov sample-based quantum diagonalization, which accumulates samples from states generated through Hamiltonian time evolution, our algorithm avoids potentially deep Trotter circuits and takes a more direct path to the ground state. Leveraging the compactness of ADAPT circuits and retaining configurations sampled at shallower depths, ASQCI exploits the increased expressivity of deeper circuits while mitigating the impact of hardware noise. We establish sufficient conditions under which the ASQCI energy estimate converges to the ground-state energy with probability one, with the expected error after $p$ ADAPT iterations scaling as $O(e^{-cp} + 1 / p)$ for a constant $c>0$. We further establish conditions under which ASQCI achieves a lower expected energy error than QSCI applied to any individual circuit in the sequence under the same total shot budget. We identify two Hamiltonian families satisfying these conditions: a spin-1/2 model on a star network and a chain of weakly coupled H$_2$ molecules. Further, we prove that with depolarizing noise, there exists a minimum iteration $p$ beyond which ASQCI produces a lower expected energy error than QSCI under the same shot budget, and we illustrate this advantage in noisy simulations for a variety of molecules.
\end{abstract}

\maketitle


\section{Introduction}


The recently proposed Quantum Selected Configuration Interaction (QSCI)~\cite{kanno_quantum-selected_2026} and Sample-based Quantum Diagonalization (SQD)~\cite{robledo-moreno_chemistry_2025} have significantly improved the capabilities of hybrid quantum-classical algorithms for ground state energy estimation. Indeed, they have enabled a high volume of experiments~\cite{barison_quantum-centric_2025,kaliakin_accurate_2024,smith2025hydrogen,kaliakin2025solvent,kaliakin2025solvent, duriez2026bandgaps,shivpuje2026diazirine,lin2025initialization,patra2025ligand,raisuddin2025promise,patra2025pigensqd,wang2026lassqd,anurag2026iqm,barroca2026surface,bazayeva2026alchemical,li_protein-ligand_2026,wray2025cuprate,shirakawa_closed-loop_2025,bazayeva2026multiprogramming,shajan_molecular_2026,david2026openshell,das2026aimd,shajan_molecular_2026,merz_crossing_2026}, with the largest implementations on around one hundred qubits with thousands of two-qubit gates, achieving energies reasonably competitive with state-of-the-art classical methods like CCSD and DMRG. The primary reason for this improvement is that these algorithms move energy estimation from quantum hardware to classical post-processing. Indeed, QSCI proposed using samples from the quantum computer to dictate the subspace where a classical diagonalization is performed, and SQD later built upon this by adding a self-consistent configuration recovery step to mitigate errors. This bypasses the need for energy estimation on quantum hardware such as in the variational quantum eignsolver (VQE)~\cite{Peruzzo_2014}, where, despite a plethora of energy estimation methods that have been developed~\cite{Torlai_Mazzola_Carleo_Mezzacapo_2020,Smith_Gray_Kim_2021,huggins_efficient_2021,huang_predicting_2020,crawford_efficient_2021,dutt_practical_2023,choiGhost2022,choiFluidFermionicFragments2023,dalfavero_measurement_2025,rowland_overlapped_2026,sawaya_non-clifford_2025}, measurement costs remained a bottleneck for relevant systems~\cite{gonthier_measurements_2022}. Although QSCI and SQD require increased classical processing, they alleviate the measurement bottleneck and are some of the most promising candidates for current and early fault-tolerant quantum computers.

%


The original convergence analysis of SQD assumes access to samples drawn from the exact ground state distribution, which can be challenging to reproduce in practice. Indeed, even a trial state with substantial ground state overlap does not guarantee a sufficiently high probability of sampling all relevant ground-state configurations. Furthermore, even when sampling directly from the ground state, QSCI and SQD can struggle to identify new determinants, as repeated measurements frequently yield previously observed configurations~\cite{reinholdt_critical_2025}. To address these difficulties, Yu et al.~\cite{yu_quantum-centric_2025} introduced Krylov SQD, which samples a sequence of time-evolved reference states and provides convergence guarantees even for inverse-polynomial initial overlaps, subject to assumptions on ground-state sparsity and the spectral gap. However, generating successive Krylov states requires simulating increasingly long time evolutions, which can lead to prohibitively deep circuits. This challenge is particularly relevant for systems with small spectral gaps, which require longer evolution times to guarantee convergence, and for molecular electronic-structure Hamiltonians, which typically contain a large number of terms. In such cases, one must invariably deal with noisier samples coming from deeper circuits, and attempt to still converge to the intended ground state energy. Thus, central challenges remain to establish practical routines that can tolerate noise and have rigorous convergence guarantees, while simultaneously relaxing requirements on initial state preparation and circuit depth.

In this paper, we introduce Accumulated Sample Quantum Configuration Interaction (ASQCI, pronounced ``ASCII''), a hybrid quantum-classical algorithm for ground state energy estimation, which mitigates these challenges. ASQCI accumulates or pools samples from successive iterations of a depth-increasing variational ansatz, which we take to be the ADAPT-VQE ansatz~\cite{grimsley_adaptive_2019}. The Hamiltonian is then classically diagonalized in the subspace spanned by the accumulated configurations. In molecular applications, each ADAPT-VQE iteration typically appends a single parameterized unitary generated by a one- or two-body excitation operator, whereas each additional time step in Krylov SQD requires evolution under the full molecular Hamiltonian. This finer control over circuit depth allows ASQCI to explore a wider range of shallow circuits before noise becomes prohibitive, while retaining configurations sampled at earlier iterations. Furthermore, ASQCI is designed to exploit the trade-off between circuit expressibility and hardware noise. While deeper circuits can introduce new configurations that improve energy estimates, increasing circuit depth also exacerbates the effects of hardware noise. By accumulating configurations across successive iterations, ASQCI leverages the increased expressibility of deeper circuits while retaining the higher-quality samples obtained from shallower ones, without requiring prior knowledge of the optimal circuit depth. 

We prove that ASQCI converges to the true ground state energy with an error that scales as $O(e^{-cp} + 1 / p)$, where $p$ is the number of iterations and $c>0$ is a Hamiltonian-dependent constant. Furthermore, we prove that, under conditions on the spectral gap, spectral width, and probability of sampling important configurations, ASQCI yields a lower energy estimate than QSCI. Importantly, this lower energy estimate occurs for the same shot budget, meaning that both algorithms have access to equal measurements. We identify two families of Hamiltonians for which this advantage holds, and we numerically demonstrate the benefits of ASQCI under realistic noise for benchmark molecular Hamiltonians. Our approach can also incorporate the configuration recovery procedure used in SQD, yielding an analogous advantage over SQD under the same assumptions.

While previous works have explored the pooling configurations from multiple quantum states, this has been in a different manner and to a less rigorous extent than we consider here. Sugisaki et al.~\cite{sugisaki_hamiltonian_2025} considered pooling configurations from multiple time-evolved states, and Mikkelsen and Nakagawa~\cite{mikkelsen_quantum-selected_2025} considered the same setting and presented numerical evidence that pooling can yield accuracy comparable to that obtained at the optimal evolution time. Our work differs by accumulating bitstrings through iterations of a depth-increasing ansatz, and by rigorously proving convergence and advantage under equal shot budgets. Pellow-Jarman et al.~\cite{pellow-jarman_hivqe_2025} considered retaining configurations across optimization iterations of a \textit{fixed} variational ansatz, but did not investigate convergence or advantage as we do here with ADAPT. Finally, the recently proposed SqDRIFT~\cite{piccinelli_quantum_2025} reduces the circuit depth associated with Krylov SQD by employing randomized approximations to Hamiltonian time evolution and accumulating samples across circuit realizations. While the authors establish rigorous convergence guarantees and numerically demonstrate an advantage over sampling from the exact ground state under a fixed shot budget, they do not establish theoretical conditions under which accumulation itself improves the energy estimate. We also remark that, while randomized Hamiltonian time evolution in SqDRIFT can incur significant time overhead (due to running many random realizations of the circuit), our algorithm only requires running a single circuit per iteration of a depth-increasing variational ansatz.

The remainder of this paper is organized as follows. We first review QSCI, SQD, and ADAPT in Sec.~\ref{sec:preliminaries}. We then present our algorithm and prove convergence and advantage in Sec.~\ref{sec:algorithms}. Finally, Sec.~\ref{sec:numerics} provides two Hamiltonian families that satisfy the conditions for advantage and shows results of numerical experiments.

\section{Preliminaries} \label{sec:preliminaries}

\subsection{QSCI}

Quantum Selected Configuration Interaction (QSCI)~\cite{kanno_quantum-selected_2026} estimates the ground state energy of an $n$-qubit Hamiltonian $\H$ by sampling a set of bitstrings
\begin{equation} \label{eqn:sampled-bitstrings-S_R}
    \mathcal{S}_R := \{ |z_1\rangle, ..., |z_R\rangle : z_i \in \{0, 1\}^n \}
\end{equation}
from a state prepared on a quantum computer, which may be an initial guess for the ground state. The integer $R$ is a hyperparameter that specifies how many bitstrings to keep, which can be, e.g., the $R$ most frequent bitstrings. After sampling, one forms the $R \times R$ Hermitian matrix
\begin{equation} \label{eqn:qsci-hamiltonian}
    [\H_R]_{ij} := \langle i | \H | j \rangle 
\end{equation}
for all $|i\rangle, |j\rangle \in \mathcal{S}_R$. It is assumed that these matrix elements can be efficiently computed (e.g., by the Slater-Condon rules for fermionic Hamiltonians). The energy estimate is then found by solving the eigenvalue problem
\begin{equation}
    \H_R \boldsymbol{c} = E_R \boldsymbol{c} .
\end{equation}
The solution gives the ground state energy estimate $E_R$, and the approximate ground state can additionally be reconstructed from the normalized CI coefficients $\boldsymbol{c}$ via
\begin{equation}
    |\psi\rangle_R = \sum_{|i\rangle \in \S_R} c_i |i\rangle .
\end{equation}
We remark that QSCI can be extended to low-lying excited states~\cite{kanno_quantum-selected_2026}, though in this work we focus our attention to ground states. In addition to presenting the QSCI algorithm, Ref.~\cite{kanno_quantum-selected_2026} presents numerical scaling studies of the value of $R$ and number of samples required to reach a desired energy accuracy for multiple chemical systems, including H$_2$O, Cr$_2$, and hydrogen chains.

\subsection{SQD}

Sample-based Quantum Diagonalization (SQD)~\cite{robledo-moreno_chemistry_2025} is similar to QSCI, but adds a configuration recovery step designed to mitigate errors on quantum computers. In this process, provided a chemical Hamiltonian that preserves spin-up and spin-down particle number, sampled bitstrings~\eqref{eqn:sampled-bitstrings-S_R} with incorrect particle numbers in either spin sector are identified. A series of stochastic bit flips is then applied to recover the correct particle number. The remaining diagonalization proceeds as in QSCI. In Ref.~\cite{robledo-moreno_chemistry_2025}, the authors prove that SQD approximates the true ground state energy to arbitrary accuracy with high probability, provided that the configurations are sampled from the exact ground state and $R$ is sufficiently large. Specifically, let $|g\rangle$ be the exact ground state and order its configuration probabilities
\begin{equation}
    p_1 \ge p_2 \ge \cdots \ge p_{2^n} 
\end{equation}
with $p_i := |\langle i | g \rangle|^2$. 
Let $m$ be the total number of configurations used, and define
\begin{equation}
    \alpha_m := \sum_{i = 1}^{m} p_i
\end{equation}
and
\begin{equation}
    \beta_m = \min_{1 \le i \le m} p_i>0 .
\end{equation}
Draw $N$ independent samples from this distribution. For any $ 0 < \eta < 1$, a sufficient shot count to observe all $m$ leading configurations with probability at least $1-\eta$  is
\begin{equation}
    N \ge \left\lceil\frac{1}{\beta_m}\ln\frac{m}{\eta}\right\rceil.
\end{equation}
Taking this shot count then guarantees that
\begin{equation}
    \Pr \left[
    0\le E_{\mathrm{SQD}}-E_0
    \le 2\sqrt{2} ||\H||
    \sqrt{1-\sqrt{\alpha_m}}
    \right]\ge1-\eta .
\end{equation}
It follows that a sufficient condition for energy error at most $\epsilon$ with probability at least $1-\eta$ is
\begin{equation}
    1-\alpha_m\le\frac{\epsilon^2}{8\|\H\|^2} .
\end{equation}
The number of samples scales polynomially if this concentration condition can be achieved with both $m$ and $\beta_m^{-1}$ polynomial in the system size.

In experiments, QSCI and SQD have reached improved accuracies as compared to prior methods for computing ground state energies on quantum computers, at the cost of increased classical processing to compute the $R \times R$ matrix~\eqref{eqn:qsci-hamiltonian} and diagonalize it. Previous methods for computing energies on quantum computers include first preparing an (approximate) ground state via an algorithm such as ADAPT-VQE~\cite{grimsley_adaptive_2019}, then measuring the energy of the state on the quantum computer. For this latter step, many methods have been developed, e.g., sorting terms into commuting sets or qubit-wise commuting sets~\cite{verteletskyi_measurement_2020}, later generalized to $k$-commuting sets~\cite{dalfavero_measurement_2025}, which can be used with algorithms such as sorted insertion~\cite{crawford_efficient_2021}. In these methods, measurements are made in multiple bases determined by how operators are partitioned into commuting sets, requiring the repeated execution of many different circuits, since measuring each set of observables requires appending different measurement basis rotation unitaries prior to measurement. Later, overlapped grouping techniques were also proposed to reduce variance~\cite{rowland_overlapped_2026}. Randomized measurement methods based on classical shadows~\cite{huang_predicting_2020} have also been proposed and used for quantum energy estimation, but these methods have generally been found to be suboptimal compared to direct (non-randomized) procedures when the Hamiltonian is known~\cite{dutt_practical_2023}. One advantage of QSCI and SQD with respect to all these prior methods is that they only require measurements in one basis (the computational basis). Removing the need to execute and measure many different circuits results in a significant decrease in measurement costs. This can provide a significant practical savings in quantum resources, especially for chemical Hamiltonians, for which the number of measurements required by direct grouping methods can be very large~\cite{gonthier_measurements_2022}. Indeed, this has been a primary reason for QSCI/SQD triggering the large recent increase in chemistry experiments on quantum computers previously mentioned.

\subsection{ADAPT}

VQE is a hybrid quantum-classical algorithm proposed to find eigenstates of a physical system\cite{Peruzzo_2014}. It uses a classical computer to minimize the energy of states prepared by a parameterized quantum circuit (the ansatz). While static VQEs fix the ansatz structure and update only its parameters, dynamic variants build the ansatz from scratch by iteratively adding new circuit blocks. While our ASQCI algorithm can be applied with any depth-increasing variational ansatz, we focus on the ADAPT-VQE ansatz for concreteness. Adaptive Derivative-Assembled Problem-Tailored VQE (ADAPT-VQE)~\cite{grimsley_adaptive_2019} dynamically constructs a problem-tailored ansatz of the form
\begin{equation} \label{eqn:adapt-ansatz}
    |\psi(\boldsymbol{\theta})\rangle
    = e^{\theta_p A_p} \cdots e^{\theta_2 A_2} e^{\theta_1 A_1} |\psi_0\rangle .
\end{equation}
The starting state $|\psi_0\rangle$ is typically a classical reference state that depends on the particular application (e.g., the Hartree--Fock state for electronic structure problems). At each iteration $j$, the algorithm selects an anti-Hermitian generator $A$ from an operator pool $\mathcal{A}$ to append to the ansatz. The selected operator is the one that maximizes the magnitude of the energy derivative (gradient) with respect to the newly appended parameter evaluated at zero,
\begin{equation} \label{eqn:adapt-gradient}
    \left.\frac{\partial}{\partial \theta}
    \langle \psi_{j-1} | e^{-\theta A} \H e^{\theta A} | \psi_{j-1} \rangle
    \right|_{\theta = 0}
    = \langle \psi_{j-1} | [\H, A] | \psi_{j-1} \rangle ,
\end{equation}
where $|\psi_{j-1}\rangle$ is the final state from the previous iteration. Because this gradient can be written as an expectation value, it can be estimated directly on a quantum computer. After appending the parameterized exponential of the selected generator, $e^{\theta_jA_j}$, all variational parameters in the circuit are reoptimized using the previous iteration's parameters as a warm start, yielding a sequence of increasingly expressive circuits that naturally serves as the input to ASQCI.

While the original proposal employed fermionic excitation operators~\cite{grimsley_adaptive_2019}, subsequent operator pools --- including the qubit~\cite{tangQubitADAPTVQEAdaptiveAlgorithm2021}, qubit excitation (QE)~\cite{yordanovQubitexcitationbasedAdaptiveVariational2021}, and coupled exchange operator (CEO)~\cite{ramoaReducingResourcesRequired2025} pools --- significantly reduce the gate counts needed to reach a target precision. In parallel, TETRIS-ADAPT-VQE~\cite{anastasiouTETRISADAPTVQEAdaptiveAlgorithm2022} lowers circuit depth by appending multiple generators acting on disjoint qubits in each iteration. Although measuring the commutator gradients~\eqref{eqn:adapt-gradient} adds overhead at each selection step, pool-structured operator grouping~\cite{anastasiouHowReallyMeasure2023b}, measurement-efficient optimization methods~\cite{jagerFastGradientfreeOptimization2025,ramoaReducingMeasurementCosts2024a}, and a favorable optimization landscape~\cite{grimsleyAdaptiveProblemtailoredVariational2023} have been shown to require orders of magnitude \textit{fewer} total measurements than static ans\"atze to achieve the same accuracy~\cite{ramoaReducingResourcesRequired2025}, alongside improved resilience to gate~\cite{daltonQuantifyingEffectGate2024} and sampling~\cite{ramoaAnsatzeNoisyVariational2022} noise.

\section{The ASQCI algorithm} \label{sec:algorithms}

\begin{figure}
    \centering
    \includegraphics[width=\linewidth]{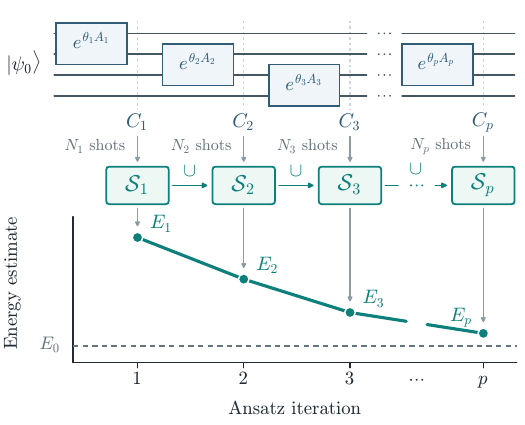}
    \caption{Schematic illustration of our ASQCI algorithm. An iterative, depth-increasing variational ground state ansatz such as ADAPT~\cite{grimsley_adaptive_2019} is applied to an initial state $|\psi_0\rangle$ to produce $p$ circuits $C_1$, ..., $C_p$. A number of bitstrings $N_i$ is sampled from each circuit, and the set of bitstrings $\mathcal{S}_i$ at the $i$th iteration includes both the bitstrings sampled in this iteration and all previous ones. We prove (Theorem~\ref{thm:adapt-qsci-convergence}) that ASQCI converges to the true ground state energy, and further (Theorem~\ref{thm:adapt-qsci-advantage}) that ASQCI produces a lower energy estimate than QSCI (the non-accumulated version) under equal shot budgets. We remark that similar results on convergence (Corollary~\ref{thm:adapt-sqd-convergence}) and improved energy estimates (Corollary~\ref{thm:adapt-sqd-advantage}) hold when we add the configuration recovery step of SQD.}
    \label{fig:overview}
\end{figure}

We consider the following ground state energy estimation problem. We work in a fixed symmetry sector containing the ground state and assume that the restricted Hamiltonian $\H$ has a unique ground state $|g\rangle$ with ground state energy $E_0$, first excited state energy $E_1$, spectral gap
\begin{equation} \label{eqn:energy-gap-assumption}
    \Delta := E_1-E_0 > 0 ,
\end{equation}
and spectral width
\begin{equation} \label{eqn:spectral-width-definition}
    W := E_{\max} - E_0 
\end{equation}
where $E_{\max}$ is the highest energy excited state.
We consider both noiseless and noisy samples. To do so, for each iteration $j$ we consider the noise parameter
\begin{equation}
     0 \le F_j \le 1
\end{equation}
and take the probability of sampling bitstring $z$ to be
\begin{equation} \label{eqn:adapt-sampling-condition}
    q_j(z) \ge F_j |\langle z|\psi_j\rangle|^2 .
\end{equation}
Thus, $F_j = 1$ corresponds to noiseless sampling, and $F_j < 1$ corresponds to noisy sampling. We emphasize that~\eqref{eqn:adapt-sampling-condition} is a lower bound and encompasses standard noise models. For example, global depolarizing noise with parameter $f$ after each ADAPT iteration produces
\begin{equation}
q_j(z) = f^j |\langle z|\psi_j\rangle|^2 + (1-f^j)\,2^{-n} .
\end{equation}
Hence, we see that~\eqref{eqn:adapt-sampling-condition} holds with $F_j = \max\{f^j, 2^{-n}\}$. More
generally, the condition~\eqref{eqn:adapt-sampling-condition} holds for any noise model in which no
error occurs in the $j$th circuit $C_j$ with probability at least $F_j$. Condition~\eqref{eqn:adapt-sampling-condition} thus succinctly captures a general class of noise models which are commonly used to model quantum hardware.

Our ASQCI algorithm is defined in Algorithm~\ref{alg:adapt-qsci}, and a graphical overview is shown in Fig.~\ref{fig:overview}. The key difference with respect to QSCI is the use of an iteratively growing variational ansatz, which we take to be the ADAPT ansatz, and the accumulation or pooling step
\begin{equation}
    \mathcal{S}_j \gets \mathcal{S}_{j-1}\cup\mathcal{B}_j
\end{equation}
where we collect all bitstrings from previous ADAPT iterations with the current iteration. We remark that we can also optionally include the configuration recovery step in SQD, as shown in Algorithm~\ref{alg:adapt-qsci}. In this case, for brevity, we will refer to the algorithm as Accumulated Sample-based Quantum Diagonalization (ASQD).
As with QSCI and SQD, the only difference between ASQCI and ASQD is whether configuration recovery is performed. We primarily state results for ASQCI, and include as corollaries the analogous results for ASQD.

\begin{algorithm}[t]
\caption{ASQCI (ASQD)}
\label{alg:adapt-qsci}
\begin{algorithmic}[1]
    \Require Hamiltonian $\H$, initial state $|\psi_0\rangle$, initial set $\mathcal S_0\neq\varnothing$ (e.g., Hartree--Fock),
             iterations $p$, shot counts $\{N_j\}_{j=1}^p$

    \State Construct circuits $C_1,\ldots,C_p$, e.g. via Algorithm~\ref{alg:adapt}

    \For{$j = 1,\ldots,p$}
        \State Sample $N_j$ bitstrings from $C_j$
        \State $\mathcal{B}_j \gets
        \begin{cases}
            \{\text{valid bitstrings}\},
                & \text{ASQCI} \\[2pt]
            \{\text{bitstrings after recovery}\},
                & \text{ASQD}
        \end{cases}$
        \State $\mathcal{S}_j \gets
               \mathcal{S}_{j-1}\cup\mathcal{B}_j$
        \State $\H_j \gets
               [\langle b|\H|c\rangle]_{b,c\in\mathcal{S}_j}$
        \State $E_j \gets \lambda_{\min}(\H_j)$
    \EndFor

    \State \Return $E_p$
\end{algorithmic}
\end{algorithm}

The ADAPT subroutine used in Algorithm~\ref{alg:adapt-qsci} is defined in Algorithm~\ref{alg:adapt}. Here, we take the operator pool $\mathcal{A}$ to consist of symmetry-preserving anti-Hermitian generators satisfying
\begin{equation} \label{eqn:operator-pool-assumption}
    \| A \| \le 1 \qquad \forall A \in \mathcal{A} ,
\end{equation}
and we take the constant $\Lambda$ to be greater than the spectral width of the Hamiltonian, i.e.,
\begin{equation} \label{eqn:lambda-definition}
    \Lambda \ge W .
\end{equation}
We also assume that the pool includes an operator with a sufficiently large energy gradient whenever the state has a nonzero residual energy. Specifically, writing
\begin{equation} \label{eqn:adapt-state-definition}
    |\psi_j\rangle := C_j|0\rangle
\end{equation}
and
\begin{equation} \label{eqn:E_j^circ-definition}
    E_j^{\mathrm{circ}} := \langle\psi_j|\H|\psi_j\rangle ,
\end{equation}
we assume that there is a constant $0 < \kappa \le 1$ such that
\begin{equation} \label{eqn:adapt-pool-condition}
    \max_{A\in\mathcal{A}}
    \bigl|\langle\psi_j|[\H,A]|\psi_j\rangle\bigr|^2 \\
    \ge
    4\kappa
    \bigl\|(\H-E_j^{\mathrm{circ}}I)|\psi_j\rangle\bigr\|^2 
\end{equation}
along the ADAPT trajectory. 

\begin{algorithm}[t]
\caption{ADAPT}
\label{alg:adapt}
\begin{algorithmic}[1]
    \Require Hamiltonian $\H$, circuit $C_0$ preparing $|\psi_0\rangle$,
             generator pool $\mathcal{A}$, iterations $p$,
             spectral width bound $\Lambda$

    \For{$j = 1,\ldots,p$}
        \State $|\psi\rangle \gets C_{j-1}|0\rangle$
        \State $g_A \gets \langle\psi|[\H,A]|\psi\rangle$
               for all $A\in\mathcal{A}$
        \State $A_j \gets \arg\max_{A\in\mathcal{A}} |g_A|$
        \State $g_j \gets g_{A_j}$
        \State $C_j \gets C_{j-1}$

        \If{$g_j \neq 0$}
            \State Optimize energy $E$ over all $\boldsymbol{\theta}$
                   to obtain $C_j$
            \If{$E(C_j) > E(C_{j-1}) - g_j^2/(4\Lambda)$}
                \State $C_j \gets
                       e^{-g_j A_j/(2\Lambda)}C_{j-1}$ \label{line:adapt-safeguard}
            \EndIf
        \EndIf
    \EndFor

    \State \Return $C_1,\ldots,C_p$
\end{algorithmic}
\end{algorithm}

Under this problem definition and conditions, we prove that ASQCI converges to the true ground state.

\begin{theorem}[ASQCI convergence]
\label{thm:adapt-qsci-convergence}
The expected ASQCI energy error after $p$ iterations is
\begin{equation}
    \mathbb{E}[E_p - E_0]
    = O \left( e^{-cp}+\frac{1}{p} \right),
\end{equation}
for a fixed number $N \ge 1$ of raw shots per iteration and
fidelities bounded below independently of $p$,
$F_j \ge F_{\min} > 0$ for all $j \ge 1$,
and
\begin{equation} \label{eqn:constant-c-definition}
    c:=\frac{\kappa(E_1-E_{\mathrm{init}})}{2\Lambda}>0 
\end{equation}
with
\begin{equation} \label{eqn:initial-energy-assumption}
    E_{\mathrm{init}}
    := \langle\psi_0|\H|\psi_0\rangle < E_1.
\end{equation}
The energy estimate $E_p$ converges almost surely to $E_0$.
\end{theorem}

We remark that in~\eqref{eqn:initial-energy-assumption}, the condition $E_{\mathrm{init}} < E_1$ can typically be satisfied in practice by running ADAPT (Algorithm~\ref{alg:adapt}), then taking the corresponding state to be the initial state $|\psi_0\rangle$ to ASQCI (Algorithm~\ref{alg:adapt-qsci}). 

A proof of Theorem~\ref{thm:adapt-qsci-convergence} is provided in Appendix~\ref{sec:convergence-proofs}. At a high level, the proof proceeds as follows. Since $\|A\| \le 1$ and $\Lambda \ge W$, we can show that each iteration of Algorithm~\ref{alg:adapt} lowers the circuit energy by at least $g_j^2/(4\Lambda)$.
Combined with~\eqref{eqn:adapt-pool-condition} and the absence of eigenvalues between $E_0$ and $E_1$, this gives $E_j^{\mathrm{circ}} - E_0 \le (E_{\mathrm{init}} - E_0)(1 - 2c)^j$ (Lemma~\ref{lemma:adapt-circuit-convergence} in Appendix~\ref{sec:convergence-proofs}), so the infidelity of the ADAPT states $|\psi_j\rangle$ with the ground state $|g\rangle$ decays exponentially with the iteration index $j$.
By the Rayleigh--Ritz principle, $E_p - E_0 \le W \sum_{z \notin S_p} \mu_z$, where $\mu_z := |\langle z|g\rangle|^2$, so it suffices to bound the expected weight on the ground state of the configurations that remain unsampled.
With $N$ shots per iteration and $F_j \ge F_{\min}$, the last $m \ge p/2$ iterations miss configuration $z$ with probability at most $\exp(-N F_{\min}\, m\, \pi_z)$, where $\pi_z$ is the average of $|\langle z|\psi_j\rangle|^2$ over those iterations and approaches $\mu_z$ exponentially fast due to the convergence of ADAPT. Hence, we get
\begin{equation}
    \mathbb{E}[E_p - E_0]
    \le \frac{4WL}{e N F_{\min}\, p}
    + \frac{4W(E_{\mathrm{init}} - E_0)}{\Delta}\, e^{-cp},
\end{equation}
where $L$ is the number of configurations in the support of $|g\rangle$.
Since the retained spaces are nested, $E_p$ is non-increasing, so $E_p - E_0$ has a nonnegative limit with zero mean, which is therefore zero almost surely by Markov's inequality.

It follows from Theorem~\ref{thm:adapt-qsci-convergence} that ASQD has the same convergence as long as the configuration recovery step retains the same bitstrings.

\begin{corollary}[ASQD convergence]
\label{thm:adapt-sqd-convergence}
Under the assumptions of
Theorem~\ref{thm:adapt-qsci-convergence}, ASQD satisfies
\begin{equation}
    \mathbb{E} [E_p^{\mathrm{ASQD}}-E_0]
    = O\!\left(e^{-cp}+\frac{1}{p}\right),
\end{equation}
with $c$ defined in~\eqref{eqn:constant-c-definition}, provided its diagonalization
space contains every configuration retained by ASQCI
from the same raw samples.
Moreover, $E_p^{\mathrm{ASQD}}$ converges to $E_0$
almost surely.
\end{corollary}

\begin{proof}
For every realization of the raw samples, the QSCI
space is contained in the SQD space. The Rayleigh--Ritz
principle therefore gives
\begin{equation}
    0\le E_p^{\mathrm{ASQD}}-E_0
    \le E_p^{\mathrm{ASQCI}}-E_0.
\end{equation}
Taking expectations proves the stated error bound.
Almost-sure convergence follows from the same inequality
and Theorem~\ref{thm:adapt-qsci-convergence}.
\end{proof}

While Theorem~\ref{thm:adapt-qsci-convergence} proves convergence, we next give a sufficient condition under which ASQCI yields a lower expected energy than QSCI applied to any single circuit in the sequence, for the same total number of shots. 

\begin{theorem}[ASQCI advantage]
\label{thm:adapt-qsci-advantage}
ASQCI  yields a lower expected energy than QSCI
applied to any individual circuit with the same
total number of shots,
\begin{equation}
    \mathbb{E}[E_p^{\mathrm{ASQCI}}] < \min_{1\le j\le p} \mathbb{E}[E_j^{\mathrm{single, QSCI}}] ,
\end{equation}
provided that 
\begin{equation}
\label{eqn:adapt-qsci-advantage-condition}
    W M_{\mathrm{pool}}^{\mathrm{ASQCI}} < \Delta\min_{1\le j\le p}M_j^{\mathrm{single, QSCI}}.
\end{equation}
\end{theorem}
Here, $M_{\mathrm{pool}}$ is the expected ground state probability omitted by pooling
\begin{equation}
\label{eqn:pooled-omitted-weight}
    M_{\mathrm{pool}}^{\mathrm{ASQCI}}
    := \sum_{|z\rangle\notin\mathcal{S}_0}
       \mu_z\prod_{j=1}^{p}(1-q_j(z))^{N_j} ,
\end{equation}
and $M_j^{\mathrm{single, QSCI}}$ is the expected ground state probability omitted from only the $j$th circuit $C_j$
\begin{equation}
\label{eqn:single-omitted-weight}
    M_j^{\mathrm{single, QSCI}}
    := \sum_{|z\rangle\notin\mathcal{S}_0}
       \mu_z(1-q_j(z))^{N_{\mathrm{tot}}} .
\end{equation}
Further, $N_j$ is the number of shots in ASQCI at iteration $j$, the total number of shots
\begin{equation}
    N_{\mathrm{tot}}:=\sum_{j=1}^{p}N_j ,
\end{equation}
is the same in both ASQCI and QSCI (at each depth), and
\begin{equation}
     \mu_z:=|\langle z|g\rangle|^2 
\end{equation}
is the probability of sampling bitstring $z$ from the exact ground state $|g\rangle$. 

As before, a similar result holds for ASQD in place of ASQCI. 

\begin{corollary}[ASQD advantage]
\label{thm:adapt-sqd-advantage}
ASQD yields a lower expected energy than SQD
applied to any individual circuit with the same total
number of raw shots,
\begin{equation}
    \mathbb{E}[E_p^{\mathrm{ASQD}}]
    < \min_{1\le j\le p}
      \mathbb{E}[E_j^{\mathrm{single,SQD}}],
\end{equation}
provided
\begin{equation}
    W M_{\mathrm{pool}}^{\mathrm{ASQD}}
    < \Delta\min_{1\le j\le p}M_j^{\mathrm{single,SQD}}.
\end{equation}
Here, $M_{\mathrm{pool}}^{\mathrm{ASQD}}$ and $M_j^{\mathrm{single,SQD}}$ are the expected ground state probabilities omitted from the pooled and single-circuit SQD diagonalization spaces, respectively, after configuration recovery.
\end{corollary}

Theorem~\ref{thm:adapt-qsci-advantage} and Corollary~\ref{thm:adapt-sqd-advantage} are proved in Appendix~\ref{sec:advantage-proofs}. At a high level, the proof of Theorem~\ref{thm:adapt-qsci-advantage} proceeds as follows.
The energy error of any configuration set $\mathcal{S}$ is bounded above and below by the ground-state probability it omits,
\begin{equation}
    \Delta \sum_{|z\rangle \notin \mathcal{S}} \mu_z
    \le E(\mathcal{S}) - E_0
    \le W \sum_{|z\rangle \notin \mathcal{S}} \mu_z
\end{equation}
(Lemma~\ref{lemma:energy-omitted-weight} in Appendix~\ref{sec:advantage-proofs}).
The upper bound follows from the Rayleigh--Ritz principle applied to the normalized projection of $|g\rangle$ onto $\operatorname{span}\mathcal{S}$, as in the proof of Theorem~\ref{thm:adapt-qsci-convergence}. The lower bound follows from the gap, since the squared overlap of any normalized state in $\operatorname{span}\mathcal{S}$ with $|g\rangle$ is at most the retained ground-state probability.
Because shots are independent, a configuration $|z\rangle \notin \mathcal{S}_0$ is missed by ASQCI with probability $\prod_{j=1}^{p}(1 - q_j(z))^{N_j}$ and by QSCI on $C_j$ with probability $(1 - q_j(z))^{N_{\mathrm{tot}}}$, so, by linearity of expectation, the expected omitted probabilities are exactly $M_{\mathrm{pool}}$ and $M_j^{\mathrm{single}}$.
Taking expectations of the upper bound for ASQCI and of the lower bound for each single circuit then gives
$\mathbb{E}[E_p - E_0] \le W M_{\mathrm{pool}} < \Delta \min_{1 \le j \le p} M_j^{\mathrm{single}} \le \min_{1 \le j \le p} \mathbb{E}[E_j^{\mathrm{single}} - E_0]$,
where the strict inequality corresponds to~\eqref{eqn:adapt-qsci-advantage-condition}. The proof of Corollary~\ref{thm:adapt-sqd-advantage} is identical to that of Theorem~\ref{thm:adapt-qsci-advantage}, with Lemma~\ref{lemma:energy-omitted-weight} applied to the configuration sets after recovery, whose expected omitted ground-state probabilities are $M_{\mathrm{pool}}^{\mathrm{SQD}}$ and $M_j^{\mathrm{single,SQD}}$ by definition.

\section{Explicit examples and numerics} \label{sec:numerics}

\subsection{Noiseless advantage}

\begin{figure}
    \centering
    \includegraphics[width=0.75\linewidth]{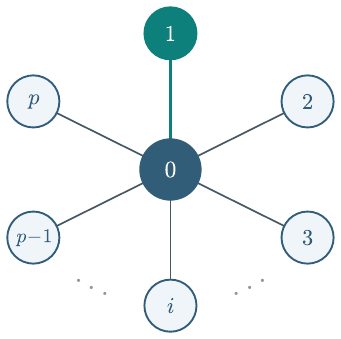}
    \caption{Geometry of the star Hamiltonian family~\eqref{eqn:star-family}, which satisfies the conditions for advantage in Theorem~\ref{thm:adapt-qsci-advantage}. Here, a central qubit $0$ couples to $p = n - 1$ boundary qubits through excitation-preserving exchange interactions (solid lines). Site $1$ has energy $8p$, while the other sites have unit energy and the central node has zero energy. Exchange strengths are $t_1 = 1$ and $t_i = 1 - i / 2p$ for $i \ge 2$. Note that only exchange couplings are drawn --- the excitation-number penalty introduces additional diagonal interactions but vanishes in the single-excitation sector.}
    \label{fig:star-hamiltonian}
\end{figure}

Here we present Hamiltonian families which satisfy the conditions of advantage for ASQCI and ASQD from Sec.~\ref{sec:algorithms}. First, we consider the Hamiltonian family defined, for all $n \ge 3$, by
\begin{equation}
\label{eqn:star-family}
    \H_n= (p+1)(\hat Q-I)^2
       +\sum_{i=1}^{p} d_i \hat{n}_i 
       -\sum_{i=1}^{p}t_i
       (a_0^\dagger a_i+a_i^\dagger a_0) ,
\end{equation}
where $p = n - 1$ is the number of ``leaves'', graphically illustrated in Fig.~\ref{fig:star-hamiltonian}. (We use $p$ here to match the number of ADAPT iterations we will run.)
Further, $a_i$ ($a_i^\dagger$) is the $i$th fermionic annihilation (creation) operator on site $i$, $\hat{n}_i = a_i^\dagger a_i$ is the number operator on site $i$, and
\begin{equation}
    \hat{Q} := \sum_{i=0}^{p}\hat n_i.
\end{equation}
We take the coefficients to be $d_1 = 8p$ and $d_i = 1$ for all $i \ge 2$, and $t_1 = 1$ and $t_i = 1 - i / 2p$ for all $i \ge 2$. There are $n = p + 1$ total sites arranged in the star geometry shown in Fig.~\ref{fig:star-hamiltonian}. The hub is qubit $0$, and qubits $1,\ldots,p$
are the leaves. The exchange interactions preserve
$\hat Q$. The number penalty is also two-local, since
\begin{equation}
    (\hat Q-I)^2
    =I-\sum_i\hat n_i
       +2\sum_{i<k}\hat n_i\hat n_k.
\end{equation}
Write $|z_i\rangle:=a_i^\dagger|0\rangle^{\otimes n}$
for the configuration with its sole excitation on
qubit $i$.

\begin{proposition}[Advantage for the star Hamiltonian family]
\label{prop:star-pooling-advantage}
For every $n \ge 3$, taking the initial state $|\psi_0\rangle = |z_0\rangle$ and initial set
$\mathcal{S}_0 = \{|z_0\rangle\}$, there exists an ADAPT generator pool $\mathcal{A}$ and a shot allocation strategy $N_j$ such that, when each optimization in Algorithm~\ref{alg:adapt} returns a global minimizer, the Hamiltonian defined by~\eqref{eqn:star-family} satisfies the advantage conditions of Theorem~\ref{thm:adapt-qsci-advantage} and Corollary~\ref{thm:adapt-sqd-advantage}, specifically
\begin{equation} \label{eqn:star-advantage-certificate}
    \frac{W M_{\mathrm{pool}}}
    {\Delta\min_{1\le j\le p}M_j^{\mathrm{single}}}
    \le\frac{1}{2}.
\end{equation}
\end{proposition}

\begin{figure}
    \centering
    \includegraphics[width=\linewidth]{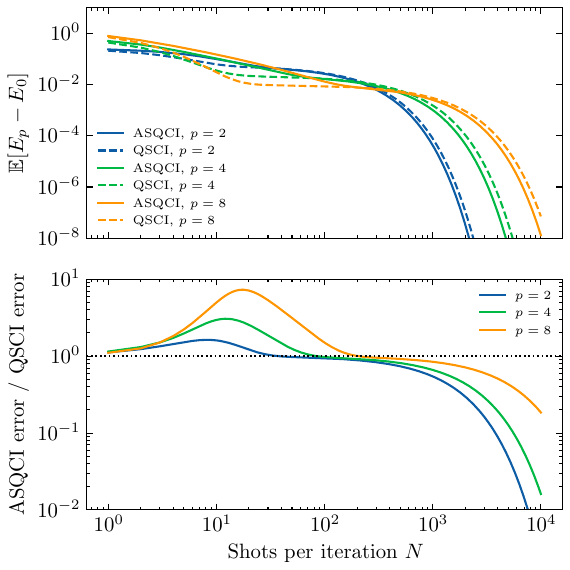}
    \caption{Numerics for Proposition~\ref{prop:star-pooling-advantage} with the star Hamiltonian family~\eqref{eqn:star-family}, sweeping over $1$-$10^4$ number of shots per iteration $N$. The QSCI energies use all bitstrings from the final iteration, while the ASQCI energies accumulate bitstrings from all iterations. The total number of bitstrings used is the same in both QSCI and ASQCI. It can be seen that the ASQCI energy error becomes smaller than the QSCI energy error for sufficiently large $N$. }
    \label{fig:star-result}
\end{figure}

The choice of generator pool which demonstrates this result is
\begin{equation}
\label{eqn:star-generator-pool}
    \mathcal{A} :=\{A_{ik}:0\le i<k\le p\}
\end{equation}
with
\begin{equation}
    A_{ik} :=a_k^\dagger a_i-a_i^\dagger a_k ,
\end{equation}
and a sufficient shot allocation strategy is
\begin{equation}
\label{eqn:star-shot-budget}
    N_j = N:=
       \left\lceil2560p^2\log(8192p^5)\right\rceil
\end{equation}
for $ 1 \le j \le p$, with $N_{\mathrm{tot}} = p N$. A proof of Proposition~\ref{prop:star-pooling-advantage} is provided in Appendix~\ref{sec:hamiltonians-which-satisfy-condition-theorems}. Figure~\ref{fig:star-result} shows numerical results of energy accuracy for the star Hamiltonian sweeping over different numbers of shots per iteration $N$, for three different Hamiltonian sizes ($p = 2, 4, 8$). While the QSCI error is lower by up to around a factor of ten for small $N$, the ASQCI error becomes smaller for sufficiently large $N$.

While Proposition~\ref{prop:star-pooling-advantage} holds for an engineered Hamiltonian family, we also consider a family of weakly coupled H$_2$ chains which arises from a more practically relevant molecular example. Specifically, consider $m\ge2$ H$_2$ molecules arranged in a linear
chain with alternating short and long distances
$d_s,d_\ell,d_s,\ldots,d_\ell,d_s$, with
$d_s=1.3\,\text{\AA}$. In the STO-3G basis, define
\begin{equation}
\label{eqn:h2-family}
    \H_m(d_\ell)
    =\sum_{r=1}^{m}h_2^{(r)}(d_s)+V_m(d_\ell).
\end{equation}
Here, $h_2^{(r)}$ is the isolated H$_2$ Hamiltonian
for molecule $r$, and $V_m$ contains the remaining
terms of the full molecular Hamiltonian. We use
orthonormal fragment orbitals, in which
$\|V_m(d_\ell)\|\to0$ as $d_\ell\to\infty$ for fixed $m$.
We work in the sector with
$N_\alpha=m$ spin-up electrons and $N_\beta=m$ spin-down electrons, and the spin-orbitals are encoded in $n=4m$ qubits.

\begin{proposition}[Advantage for weakly coupled H$_2$ molecules]
\label{prop:h2-pooling-advantage}
For every $m\ge2$, 
there exists an initial state, an ADAPT generator pool
$\mathcal A$, an initial set $\mathcal S_0$, and a shot allocation strategy $\{N_j\}$
such that, when each optimization in Algorithm~\ref{alg:adapt} returns a global minimizer,  there is a finite separation
$d_\ell^\star(m)$ for which the Hamiltonians in
Eqn.~\eqref{eqn:h2-family} satisfy
\begin{equation}
\label{eqn:h2-advantage-certificate}
    \frac{W M_{\mathrm{pool}}}
    {\Delta\min_{0\le j\le p}M_j^{\mathrm{single}}}
    <1
\end{equation}
for all $d_\ell\ge d_\ell^\star(m)$, with $p=m$
ADAPT updates. Thus, the advantage conditions of
Theorem~\ref{thm:adapt-qsci-advantage} and Corollary~\ref{thm:adapt-sqd-advantage} hold.
\end{proposition}

The construction uses the pool of all generalized,
spin-number-preserving single and double transfer
generators $A=T-T^\dagger$. $\mathcal S_0$ contains only the all-bonding determinant. The initial state is
\begin{equation}
\label{eqn:h2-initial-state}
    |\psi_0\rangle
    =|\eta(\theta_s)\rangle_1
      \otimes|\eta(\pi/4)\rangle^{\otimes(m-1)},
\end{equation}
where
\begin{equation}
\label{eqn:h2-pair-state}
    |\eta(\theta)\rangle
    :=\cos\theta\,|B^2\rangle-\sin\theta\,|A^2\rangle.
\end{equation}
Here, $|B^2\rangle$ and $|A^2\rangle$ denote the
doubly occupied bonding and antibonding orbitals,
respectively. The angle $\theta_g$ gives the isolated
H$_2$ ground state, and we take
$\theta_s=\pi/4+2\theta_g-10^{-2}$.
The initial-state preparation is fixed, while all
appended ADAPT angles are globally reoptimized. The shot allocation samples only the initial circuit
$C_0$ and the first updated circuit $C_1$, i.e. $N_0 + N_1 = N_\textrm{tot}$.
With the allocation specified in the proof, a sufficient
total budget scales as
$N_{\mathrm{tot}}=O(2^m[m+\log m])$.
Every individual circuit $C_0,\ldots,C_p$ receives
all $N_{\mathrm{tot}}$ shots in the comparison. A proof of Proposition~\ref{prop:h2-pooling-advantage},
including a sufficient bound on the finite coupling,
is provided in
Appendix~\ref{sec:hamiltonians-which-satisfy-condition-theorems}.

\subsection{Noisy advantage}

Last, we assess the performance of the ASQCI algorithm in the presence of noise. This is the primary setting in which we expect an advantage, since accumulating bitstrings is designed to balance the trade-off between increased algorithm accuracy and increased hardware noise as $p$ increases. A common way to model hardware noise is to apply a global depolarizing channel with parameter $0 \le f \le 1$, defined by its action on a $d = 2^n$ dimensional density matrix $\rho$
\begin{equation} \label{eqn:depolarizing}
    \mathcal{E}_f (\rho) = f \rho + (1 - f) I / 2^n ,
\end{equation}
after every layer of operations. After $p$ such operation layers, it follows that
\begin{equation}
    \rho \mapsto f^p \rho + (1 - f^p) I / 2^n . 
\end{equation}

\begin{proposition}[Advantage under noise]
\label{prop:pooling-advantage-noise}
    Under the assumptions of Sec.~\ref{sec:algorithms}, for the global depolarizing channel~\eqref{eqn:depolarizing} with $0 < f < 1$, there exist $p_\star$ and $N^\star$ such that ASQCI yields a lower expected energy than QSCI applied to the final circuit $C_p$ with the same total number of shots,
    \begin{equation}
    \label{eqn:noise-energy-advantage}
        \mathbb{E}[E_p^{\mathrm{ASQCI}}] < \mathbb{E}[E_p^{\mathrm{single, QSCI}}],
    \end{equation}
    for every iteration $p$ and per-iteration shot count $N$ satisfying
    \begin{equation} \label{eqn:depolarizing-depth-condition}
        p \ge \max\{p_\star, p_1\}
    \end{equation}
    and
    \begin{equation} \label{eqn:depolarizing-shot-condition}
        N^\star \le N \le \frac{(1 - f)(2^n - 1)\ln 2}{f}.
    \end{equation}
\end{proposition}
Here, $E_p^{\mathrm{ASQCI}}$ is the ASQCI energy computed with $N$ shots from each ADAPT iteration, and $E_p^{\mathrm{single, QSCI}}$ is the QSCI energy computed with all $pN$ shots from the final circuit $C_p$. For a nonempty valid initial set $\mathcal{S}_0$ with retained ground-state probability
\begin{equation}
\label{eqn:depolarizing-w0}
    w_0 := \sum_{|z\rangle \in \mathcal{S}_0} \mu_z < 1,
\end{equation}
$p_\star$ is any positive ADAPT iteration whose circuit energy satisfies
\begin{equation}
\label{eqn:depolarizing-pstar-condition}
    E_{p_\star}^{\mathrm{circ}} - E_0 < \frac{\Delta^2(1 - w_0)}{8W}.
\end{equation}
Writing the configurations in the support of $|\psi_{p_\star}\rangle$ together with the initial set as
\begin{equation}
\label{eqn:depolarizing-Tstar}
    \mathcal{T}_\star := \mathcal{S}_0 \cup \bigl\{\,|z\rangle : \langle z|\psi_{p_\star}\rangle \ne 0\,\bigr\},
\end{equation}
the smallest signal probability among the newly required configurations is
\begin{equation}
\label{eqn:depolarizing-betastar}
    \beta_\star := f^{p_\star} \min_{|z\rangle \in \mathcal{T}_\star \setminus \mathcal{S}_0} |\langle z|\psi_{p_\star}\rangle|^2 > 0.
\end{equation}
The minimum per-iteration shot count is then
\begin{equation}
\label{eqn:depolarizing-sufficient-shots}
    N^\star := \left\lceil \frac{1}{\beta_\star} \ln\frac{8W}{\Delta} \right\rceil,
\end{equation}
and the depth threshold is
\begin{equation}
\label{eqn:depolarizing-p1}
    p_1 := \left\lceil \frac{2}{1 - f} \ln\frac{4N}{1 - f} \right\rceil.
\end{equation}
A proof of Proposition~\ref{prop:pooling-advantage-noise} is provided in Appendix~\ref{sec:noisy-pooling-advantage-proof}.

For the remainder of this section, we focus on numerical simulations of molecular systems under noise. To do so, we use the modified channel
\begin{equation} \label{eqn:noise-model}
    \rho \mapsto f^p \rho 
\end{equation}
where we drop the identity/maximally mixed term from the depolarizing channel~\eqref{eqn:depolarizing}. 
This map is completely positive, but it is not trace preserving. The primary reason we use this map instead of using~\eqref{eqn:depolarizing} is the $2^n$ term in the upper bound on the number of shots $N$ for advantage in~\eqref{eqn:depolarizing-shot-condition}. Conceptually, this occurs because the identity/maximally mixed state leads to uniform random sampling at sufficient depth. For moderately-sized systems, which we need to consider for numerical simulation to be tractable, uniform random sampling is very likely to produce important bitstrings in the QSCI energy calculation. This can lead to artificial results in which QSCI performs very well under noise. We call this artificial because this would not scale to larger systems, where uniform random sampling is not likely to produce any useful bitstrings for QSCI due to the increased size of the Hilbert space, and the energy would be very poor. Thus, we use~\eqref{eqn:noise-model} for our numerical simulations with moderately-sized molecules. We remark that Proposition~\ref{prop:pooling-advantage-noise} holds for~\eqref{eqn:noise-model} for all $p \ge \max\{p_\star, p_1\}$ (as in~\eqref{eqn:depolarizing-depth-condition}) and for all $N \ge N^\star$ (with no upper bound as in~\eqref{eqn:depolarizing-shot-condition}). This is explicitly shown in Appendix~\ref{sec:noisy-pooling-advantage-proof}. Finally, while our primary motivation for~\eqref{eqn:noise-model} is avoiding artificially good results from random sampling, we remark that the channel~\eqref{eqn:noise-model} has also been studied as a flagged depolarizing channel post-selected on no error events~\cite{fanizza_quantum_2020}.


\begin{figure}
    \centering
    \includegraphics[width=\linewidth]{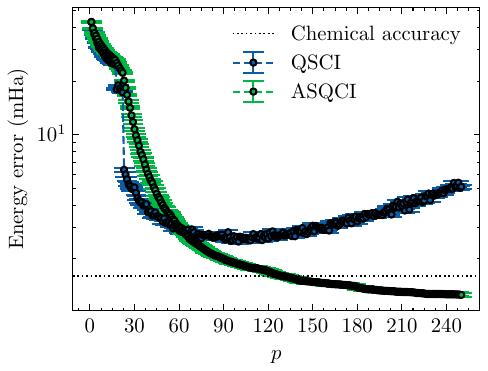}
    \caption{Energy comparisons of QSCI and ASQCI for a water molecule in the STO-3g basis ($n = 14$ qubits) with $f = 0.99$ noise~\eqref{eqn:noise-model} applied after each ADAPT iteration. Each QSCI energy calculation uses $N p$ samples from the current iteration and each ASQCI energy calculation uses $N$ samples from each of the $p$ iterations. Here, we take $N = 100$. As shown, the ASQCI energy becomes lower than the QSCI energy after around $p = 60$ ADAPT iterations. At higher depths, the QSCI energy begins to diverge due to noise. In contrast, the ASQCI energy continues to improve and reaches chemical accuracy, a common target corresponding to an error of $1.6$ mHa. Error bars show one standard error over 256 independent runs.}
    \label{fig:h2o}
\end{figure}

\begin{figure*}
    \centering
    \includegraphics[width=\textwidth]{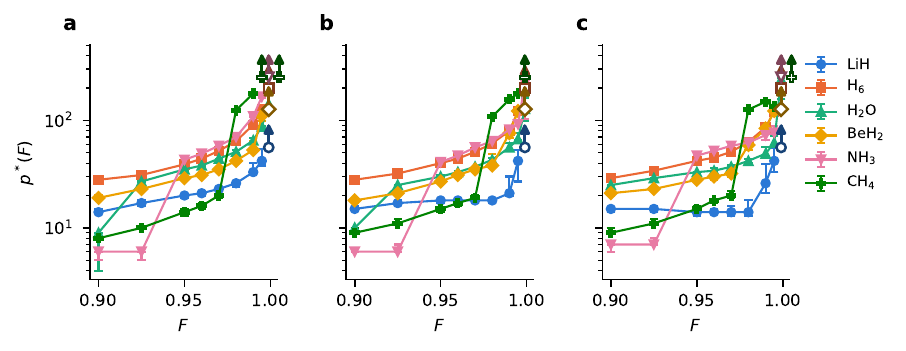}
    \caption{Crossover depth (ansatz iteration) beyond which ASQCI outperforms QSCI for a collection of small molecules. The molecular Hamiltonians are constructed in the STO-3G basis and mapped to $12$--$18$ qubits with the Jordan--Wigner transformation, at experimental equilibrium geometries from the NIST CCCBDB~\cite{NIST_CCCBDB}. For each molecule and per-layer fidelity $F$, $p^*(F)$ is the smallest ADAPT depth such that, for every $p \ge p^*$, ASQCI has lower mean energy than QSCI as estimated from $100p$ shots subject to the noise model described in~\eqref{eqn:noise-model}.  The Hartree--Fock determinant is always included. Subspaces are built from (\textbf{a}) the sampled determinants $\{(\alpha,\beta)\}$, (\textbf{b}) the product $\alpha\times\beta$ of sampled spin strings, and (\textbf{c}) $(\alpha\cup\beta)^2$, the product of the union of sampled $\alpha$ and $\beta$ strings. Means are taken over 2048 independent trials, and error bars show 95\% bootstrap confidence intervals. Open markers with arrows indicate lower bounds where ASQCI is not yet ahead at the maximum tested depth, which occur primarily at $F=0.999$.  The only exception to this is CH$_4$ in ($\textbf{a}$) at $F=0.995$.}
    \label{fig:molecules}
\end{figure*}

First, we apply QSCI and ASQCI to a water molecule in the STO-3g basis ($n = 14$ qubits). The results, shown in Fig.~\ref{fig:h2o}, demonstrate the energy advantage compared to QSCI. We emphasize that each QSCI energy evaluation is run with $N p$ samples from the current ADAPT iteration, while each ASQCI energy evaluation is run with $N$ shots from each of the current and previous $p$ iterations. This ensures that the total shot budgets are equal at any $p$ for both QSCI and ASQCI. While the QSCI energy is initially better, the ASQCI energy becomes better around $p = 60$ iterations, illustrating the noise robustness of ASQCI. After around $p = 90$ iterations, the QSCI energy begins to diverge as noise dominates, but the ASQCI energy estimate keeps decreasing and surpasses chemical accuracy, taken to be $1.6$ mHa. We remark that it is possible for there to be an iteration $p$ such that allocating all $N p_{\mathrm{max}}$ shots for QSCI at this iteration outperforms ASQCI at $p_{\mathrm{max}}$. However, this would require prior knowledge of which depth is optimal, while ASQCI enables smooth convergence with a pre-defined shot allocation without requiring such knowledge. We also remark that the error model~\eqref{eqn:noise-model} used here does not satisfy the $F_j \ge F_\text{min} > 0$ requirement for convergence in Theorem~\ref{thm:adapt-qsci-convergence}, so the ASQCI energy error going to zero is not guaranteed in this setting.

Next, we repeat this experiment for a larger set of molecules which are commonly used as benchmarks in quantum computational chemistry~\cite{sawaya_hamlib_2023}. The molecular Hamiltonians are constructed in the STO-3G basis and mapped to $12$--$18$ qubits with the Jordan--Wigner transformation, at experimental equilibrium geometries from the NIST CCCBDB~\cite{NIST_CCCBDB}.  H$_6$ is a linear chain with $1.0$~\AA{} spacing.  Rather than showing the energy error as a function of ADAPT depth for each molecule and noise $f$, we summarize each case by a single number, the crossover depth $p^*(f).$  In Fig.~\ref{fig:h2o}, ASQCI is worse than QSCI at shallow depths and better beyond some depth $p^* \approx 60$.  We define $p^*(f)$ as the smallest depth such that ASQCI has lower mean error than QSCI at every $p \geq p^*$, at equal total shot budget for noise $f$. Figure~\ref{fig:molecules} shows $p^*(f)$ for a collection of molecules across three subspace constructions.  Across all tested molecules and subspace constructions, $p^*(f)$ grows with fidelity.  At the highest fidelities, only a lower bound is available. The full error ratio as a function of depth from which $p^*(f)$ is extracted is shown in full in Appendix~\ref{sec:additional-numerics} (Fig.~\ref{fig:molecules_supplement}).

\section{Conclusion}

We introduced Accumulated Sample Quantum Configuration Interaction (ASQCI), a hybrid quantum-classical algorithm for ground state energy estimation, that accumulates configurations (sampled bitstrings) from multiple iterations of a depth-increasing variational ansatz. We also introduced Accumulated Sample-based Quantum Diagonalization (ASQD), which includes the configuration recovery step of SQD in ASQCI. Taking the ADAPT ansatz for concreteness, we proved that ASQCI and ASQD converge almost surely to the exact ground state energy with expected error scaling as $O(e^{-cp} + 1/p)$ under general sampling-fidelity conditions that encompass standard noise models (Theorem~\ref{thm:adapt-qsci-convergence} and Corollary~\ref{thm:adapt-sqd-convergence}). We further established sufficient conditions under which ASQCI and ASQD yield strictly lower expected energy estimates than their single-circuit counterparts (QSCI and SQD) under equal total shot budgets (Theorem~\ref{thm:adapt-qsci-advantage} and Corollary~\ref{thm:adapt-sqd-advantage}). We exhibited two explicit Hamiltonian families --- a star-network model and a chain of weakly coupled H$_2$ molecules --- for which this advantage holds in the noiseless regime (Propositions~\ref{prop:star-pooling-advantage} and~\ref{prop:h2-pooling-advantage}). In the presence of noise, we proved an advantage for ASQCI over single-circuit QSCI under global depolarizing noise as well as under a post-selected depolarizing channel (Proposition~\ref{prop:pooling-advantage-noise}), and demonstrated in numerical simulations with common molecular Hamiltonians that ASQCI consistently outperforms QSCI beyond a fidelity-dependent crossover depth without requiring prior knowledge of an optimal circuit depth.

Several promising directions remain for future work. Most directly, while our noisy theoretical analysis and molecular benchmarks allocate shots uniformly across ansatz iterations, Theorem~\ref{thm:adapt-qsci-advantage} permits arbitrary shot allocations $\{N_j\}$, and our weakly coupled H$_2$ construction already illustrates the benefit of concentrating shots on selected depths. Designing non-uniform or adaptive shot allocation schemes --- i.e., allocating more shots to more informative or accurate ansatz iterations under a fixed total shot budget --- could substantially accelerate convergence and further improve energy estimates. Additional directions include pairing ASQCI and ASQD with more compact adaptive operator pools (such as CEO or TETRIS-ADAPT-VQE), benchmarking performance under hardware-realistic gate and readout noise models as well as on quantum processors for larger active spaces, and extending the accumulated sampling framework to low-lying excited states.

\section*{Code and data availability} 

Software to reproduce numerical results, as well as formal verification of all labeled results (theorems, propositions, etc.) in Lean 4~\cite{demoura2021lean4} using Mathlib~\cite{mathlib2020},  is available at~\cite{github}.

\section*{Acknowledgments} 

This work was supported by Wellcome Leap as part of the Q4Bio Program, and by the NIH as part of the Quantum Computing Challenge. We acknowledge the use of generative AI (OpenAI's GPT-6 Astra, Google's Gemini 4 Neon, and Anthropic's Claude Opus 5.5 and Sonnet 5.5) for help with proofs, verification, and numerics.

\bibliography{refs}

\clearpage
\onecolumngrid
\appendix

\section{Proof of Theorem~\ref{thm:adapt-qsci-convergence}} \label{sec:convergence-proofs}

To prove Theorem~\ref{thm:adapt-qsci-convergence}, we use the following lemma.

\begin{lemma}
\label{lemma:adapt-circuit-convergence}
Under the Hamiltonian, initialization, and operator-pool
assumptions in Sec.~\ref{sec:algorithms}, Algorithm~\ref{alg:adapt} guarantees
\begin{equation} \label{eqn:lemma1-energy-bound}
    0 \le E_j^{\mathrm{circ}} - E_0
    \le (E_{\mathrm{init}}-E_0)\gamma^j
\end{equation}
at every iteration $1 \le j \le p$, where
\begin{equation}
    \gamma:=
    1-\frac{\kappa(E_1-E_{\mathrm{init}})}{\Lambda}
    \in[0,1).
\end{equation}
\end{lemma}

\begin{proof}
Fix $0 \le j < p$, and let $A$ be the generator selected
by the largest-gradient rule at iteration $j+1$ of
Algorithm~\ref{alg:adapt}. Define
\begin{equation}
    f(\theta):=
    \langle\psi_j|e^{-\theta A}\H e^{\theta A}|\psi_j\rangle
\end{equation}
and
\begin{equation}
    g:=f'(0).
\end{equation}
Because $\|A\|\le1$, centering $\H$ at the midpoint of its
spectrum gives
\begin{equation}
    |f''(\theta)|
    \le \|[[\H,A],A]\|
    \le 2W
    \le 2\Lambda .
\end{equation}
Consequently,
$f(\theta)\le f(0)+g\theta+\Lambda\theta^2$.
The fallback step (Line~\ref{line:adapt-safeguard}) $\theta=-g/(2\Lambda)$ therefore gives
\begin{equation}
    f\!\left(-\frac{g}{2\Lambda}\right)
    \le E_j^{\mathrm{circ}}-\frac{g^2}{4\Lambda}.
\end{equation}
Algorithm~\ref{alg:adapt} accepts an optimized circuit only
if it achieves at least this decrease; otherwise, it uses
the fallback step. Thus, the largest-gradient selection
and the pool condition imply
\begin{equation}
\label{eqn:adapt-energy-decrease}
    E_j^{\mathrm{circ}}-E_{j+1}^{\mathrm{circ}}
    \ge \frac{g^2}{4\Lambda}
    \ge \frac{\kappa}{\Lambda}
    \bigl\|(\H-E_j^{\mathrm{circ}}I)|\psi_j\rangle\bigr\|^2 .
\end{equation}
Since $\H$ has no eigenvalues strictly
between $E_0$ and $E_1$,
\begin{equation}
    (\H-E_0I)(\H-E_1I) \succeq 0.
\end{equation}
Taking its expectation in $|\psi_j\rangle$ and rearranging
gives
\begin{equation}
    \bigl\|(\H-E_j^{\mathrm{circ}}I)|\psi_j\rangle\bigr\|^2
    \ge{}
    (E_j^{\mathrm{circ}}-E_0) (E_1-E_j^{\mathrm{circ}}).
\end{equation}
Equation~\eqref{eqn:adapt-energy-decrease} also shows that
the circuit energy never increases. Hence
\begin{equation}
    E_1-E_j^{\mathrm{circ}}
    \ge E_1-E_{\mathrm{init}}>0.
\end{equation}
Combining these inequalities yields the contraction
\begin{equation}
    E_{j+1}^{\mathrm{circ}}-E_0
    \le \gamma(E_j^{\mathrm{circ}}-E_0),
\end{equation}
where
$\gamma=1-\kappa(E_1-E_{\mathrm{init}})/\Lambda\in[0,1)$.
Iterating this inequality gives
\begin{equation}
    E_j^{\mathrm{circ}}-E_0
    \le (E_{\mathrm{init}}-E_0)\gamma^j.
\end{equation}
The lower bound $0 \le E_j^{\mathrm{circ}} - E_0$ follows from the variational principle.
\end{proof}

We now prove Theorem~\ref{thm:adapt-qsci-convergence} using Lemma~\ref{lemma:adapt-circuit-convergence}. 

\begin{proof}
Define
\begin{align}
    \mu_z &:=|\langle z|g\rangle|^2 \\
    \mathcal{G}& :=\{z:\mu_z>0\} \\
    L & :=|\mathcal{G}| \\
    e_{\mathrm{init}} &:=E_{\mathrm{init}}-E_0 .
\end{align}
Let $P_p$ be the orthogonal projector onto the nonempty
retained space $\operatorname{span}\mathcal{S}_p$, and let
$w_p$ denote the retained ground-state probability:
\begin{equation}
\begin{aligned}
    P_p &:= \sum_{|z\rangle\in\mathcal{S}_p}
                  |z\rangle\langle z|, \\
    w_p &:= \langle g|P_p|g\rangle
         = \sum_{|z\rangle\in\mathcal{S}_p}\mu_z.
\end{aligned}
\end{equation}
If $w_p>0$, the normalized projection
\begin{equation}
    |\phi_p\rangle := \frac{P_p|g\rangle}{\sqrt{w_p}}
\end{equation}
belongs to the retained space and has ground-state fidelity
\begin{equation}
    |\langle g|\phi_p\rangle|^2
    = \frac{|\langle g|P_p|g\rangle|^2}{w_p}
    = w_p.
\end{equation}
Since $E_p$ is the minimum energy among normalized states
in the retained space, the Rayleigh--Ritz
principle gives
\begin{equation}
    0\le E_p-E_0
    \le \langle\phi_p|(\H-E_0 I)|\phi_p\rangle.
\end{equation}
To bound the right-hand side, note that $\H-E_0 I$
annihilates $|g\rangle$, while its eigenvalues on the
orthogonal complement lie between zero and
$W=E_{\max}-E_0$. Hence
\begin{equation}
    0\preceq \H-E_0 I
    \preceq W\bigl(I-|g\rangle\langle g|\bigr).
\end{equation}
Taking the expectation in $|\phi_p\rangle$ and using the Rayleigh--Ritz principle, it follows that
\begin{equation}
\label{eqn:omitted-weight-bound}
\begin{aligned}
    0\le E_p-E_0
    &\le W\bigl(1-|\langle g|\phi_p\rangle|^2\bigr) \\
    &= W(1-w_p) \\
    &= W\sum_{|z\rangle\notin\mathcal{S}_p}\mu_z.
\end{aligned}
\end{equation}
If $w_p=0$, the normalized projection is undefined,
but the omitted probability is one. Rayleigh--Ritz
still guarantees $E_0\le E_p\le E_{\max}$, so
Eqn.~\eqref{eqn:omitted-weight-bound} holds in this case
as well.

To bound the omitted weight, consider the last half of
the pooling iterations. Set
\begin{equation}
    s:=\lfloor p/2\rfloor+1,
    \qquad m:=p-s+1\ge p/2,
\end{equation}
and define
\begin{equation}
    \pi_z:=
    \frac{1}{m}\sum_{j=s}^{p}|\langle z|\psi_j\rangle|^2 .
\end{equation}
Since shots are sampled independently, and from the sampling bound~\eqref{eqn:adapt-sampling-condition}, we have
\begin{equation}
    \Pr(|z\rangle\notin\mathcal{S}_p)
    \le \prod_{j=s}^{p}(1-q_j(z))^N 
    \le e^{-T\pi_z}.
\end{equation}
where
\begin{equation}
    T:=N F_{\min} m .
\end{equation}
Earlier samples can only reduce this probability.

Aligning each state's global phase with that of
$|g\rangle$, the spectral gap and
Lemma~\ref{lemma:adapt-circuit-convergence} give
\begin{equation}
    \bigl\||\psi_j\rangle-|g\rangle\bigr\|^2
    \le \frac{2(E_j^{\mathrm{circ}}-E_0)}{\Delta}
    \le \frac{2e_{\mathrm{init}}}{\Delta}\gamma^j.
\end{equation}
Applying the reverse triangle inequality to the vectors
$[\langle z|\psi_j\rangle]_{j=s}^{p}$ and
$[\langle z|g\rangle]_{j=s}^{p}$ therefore yields
\begin{equation}
    \sum_z(\sqrt{\mu_z}-\sqrt{\pi_z})^2
    \le \frac{1}{m}\sum_{j=s}^{p}
       \bigl\||\psi_j\rangle-|g\rangle\bigr\|^2 
    \le \frac{2e_{\mathrm{init}}}{\Delta}\gamma^{p/2}.
\end{equation}

Using the inequalities
\begin{equation}
    \mu_z\le
    2\pi_z+2(\sqrt{\mu_z}-\sqrt{\pi_z})^2
\end{equation}
and
\begin{equation}
    x e^{-Tx}\le\frac{1}{\mathrm{e}T},
    \qquad x\ge0,
\end{equation}
Eqn.~\eqref{eqn:omitted-weight-bound} gives
\begin{equation}
\begin{aligned}
    \mathbb{E}[E_p-E_0]
    &\le W\sum_{z\in\mathcal{G}}\mu_z e^{-T\pi_z} \\
    &\le \frac{2WL}{\mathrm{e}T}
       +\frac{4We_{\mathrm{init}}}{\Delta}\gamma^{p/2} \\
    &\le \frac{4WL}{\mathrm{e}NF_{\min}p}
       +\frac{4We_{\mathrm{init}}}{\Delta}\gamma^{p/2}.
\end{aligned}
\end{equation}
Since
\begin{equation}
    \gamma=1-2c,
    \qquad \gamma^{p/2}\le e^{-cp},
\end{equation}
and $L$ is finite for a fixed Hamiltonian, this proves
\begin{equation}
    \mathbb{E}[E_p-E_0]
    =O\!\left(e^{-cp}+\frac{1}{p}\right).
\end{equation}

Finally, let
\begin{equation}
    X_\infty := \lim_{p\to\infty}(E_p-E_0).
\end{equation}
Since $X_\infty \ge 0$ and $\mathbb{E}[X_\infty]=0$,
Markov's inequality gives, for every $\epsilon>0$,
\begin{equation}
    \Pr(X_\infty\ge\epsilon)
    \le \frac{\mathbb{E}[X_\infty]}{\epsilon}=0.
\end{equation}
Therefore $X_\infty=0$ almost surely, and hence
$E_p$ converges to $E_0$ almost surely.

\end{proof}

\section{Proofs of advantage theorems (Theorem~\ref{thm:adapt-qsci-advantage} and Corollary~\ref{thm:adapt-sqd-advantage})} \label{sec:advantage-proofs}

We prove Theorem~\ref{thm:adapt-qsci-advantage} and Corollary~\ref{thm:adapt-sqd-advantage}. Both proofs use the following relation between energy
error and omitted ground-state probability. Here, all
configuration sets belong to the fixed symmetry
sector, and we assume all diagonalization spaces are nonempty.

\begin{lemma}[Energy bounds from omitted probability]
\label{lemma:energy-omitted-weight}
Under the Hamiltonian assumptions of
Sec.~\ref{sec:algorithms}, let $\mathcal{S}$ be a
nonempty configuration set and let $E(\mathcal{S})$
be the lowest eigenvalue of $\H$ restricted to
$\operatorname{span}\mathcal{S}$. Then
\begin{equation}
\label{eqn:energy-omitted-weight-bounds}
    \Delta\sum_{|z\rangle\notin\mathcal{S}}\mu_z
    \le E(\mathcal{S})-E_0
    \le W\sum_{|z\rangle\notin\mathcal{S}}\mu_z,
\end{equation}
where $\mu_z:=|\langle z|g\rangle|^2$.
\end{lemma}

\begin{proof}
Let $P_{\mathcal{S}}$ be the orthogonal projector onto
$\operatorname{span}\mathcal{S}$, and define the retained
ground-state probability
\begin{equation}
    w_{\mathcal{S}}
    := \langle g|P_{\mathcal{S}}|g\rangle
    = \sum_{|z\rangle\in\mathcal{S}}\mu_z.
\end{equation}
The operator $\H-E_0 I$ vanishes on $|g\rangle$ and
has eigenvalues between $\Delta$ and $W$ on its
orthogonal complement. Therefore,
\begin{equation}
    \Delta\bigl(I-|g\rangle\langle g|\bigr)
    \preceq \H-E_0 I
    \preceq W\bigl(I-|g\rangle\langle g|\bigr).
\end{equation}

For any normalized
$|v\rangle\in\operatorname{span}\mathcal{S}$,
Cauchy--Schwarz gives
\begin{equation}
    |\langle g|v\rangle|^2
    = |\langle g|P_{\mathcal{S}}|v\rangle|^2
    \le w_{\mathcal{S}}.
\end{equation}
Consequently,
\begin{equation}
    \langle v|\H|v\rangle-E_0
    \ge \Delta\bigl(1-|\langle g|v\rangle|^2\bigr)
    \ge \Delta(1-w_{\mathcal{S}}).
\end{equation}
Minimizing over $|v\rangle$ proves the lower bound.

If $w_{\mathcal{S}}>0$, define the normalized projection
\begin{equation}
    |\phi_{\mathcal{S}}\rangle
    := \frac{P_{\mathcal{S}}|g\rangle}
             {\sqrt{w_{\mathcal{S}}}}.
\end{equation}
Its squared overlap with $|g\rangle$ is
$w_{\mathcal{S}}$. The Rayleigh--Ritz principle and the
upper operator inequality therefore give
\begin{equation}
\begin{aligned}
    E(\mathcal{S})-E_0
    &\le
    \langle\phi_{\mathcal{S}}|\H|\phi_{\mathcal{S}}\rangle-E_0 \\
    &\le W(1-w_{\mathcal{S}}).
\end{aligned}
\end{equation}
If $w_{\mathcal{S}}=0$, the same upper bound follows
from $E(\mathcal{S})\le E_{\max}$.
Finally,
\begin{equation}
    1-w_{\mathcal{S}}
    = \sum_{|z\rangle\notin\mathcal{S}}\mu_z,
\end{equation}
which proves the claim.
\end{proof}

\begin{proof}[Proof of Theorem~\ref{thm:adapt-qsci-advantage}]
Fix the circuits $C_1,\ldots,C_p$ and shot counts
$N_1,\ldots,N_p$. Both ASQCI and the
single-circuit QSCI calculations retain every distinct
valid configuration observed together with the same
initial set $\mathcal{S}_0$.

For any valid $|z\rangle\notin\mathcal{S}_0$,
independence of the raw shots gives
\begin{equation}
    \Pr\bigl(|z\rangle\notin\mathcal{S}_p\bigr)
    = \prod_{j=1}^{p}(1-q_j(z))^{N_j}.
\end{equation}
Let $\mathcal{S}_j^{\mathrm{single}}$ be the retained
set obtained using all $N_{\mathrm{tot}}$ raw shots
from $C_j$. Similarly,
\begin{equation}
    \Pr\bigl(|z\rangle\notin\mathcal{S}_j^{\mathrm{single}}\bigr)
    = (1-q_j(z))^{N_{\mathrm{tot}}}.
\end{equation}
Configurations in $\mathcal{S}_0$ are always retained.
Thus, by linearity of expectation and the definitions
in Eqs.~\eqref{eqn:pooled-omitted-weight}
and~\eqref{eqn:single-omitted-weight},
\begin{equation}
\begin{aligned}
    \mathbb{E}\!\left[
        \sum_{|z\rangle\notin\mathcal{S}_p}\mu_z
    \right]
    &= M_{\mathrm{pool}}, \\
    \mathbb{E}\!\left[
        \sum_{|z\rangle\notin\mathcal{S}_j^{\mathrm{single}}}\mu_z
    \right]
    &= M_j^{\mathrm{single}}.
\end{aligned}
\end{equation}

Applying Lemma~\ref{lemma:energy-omitted-weight} to
these retained sets, taking expectations, and using
Eq.~\eqref{eqn:adapt-qsci-advantage-condition} gives
\begin{equation}
\begin{aligned}
    \mathbb{E}[E_p-E_0]
    &\le W M_{\mathrm{pool}} \\
    &< \Delta\min_{1\le j\le p}M_j^{\mathrm{single}} \\
    &\le \min_{1\le j\le p}
          \mathbb{E}[E_j^{\mathrm{single}}-E_0].
\end{aligned}
\end{equation}
Adding $E_0$ proves the claimed advantage.
\end{proof}

\begin{proof}[Proof of Corollary~\ref{thm:adapt-sqd-advantage}]
Let $\mathcal{S}_p^{\mathrm{SQD}}$ be the final
configuration set used by ASQD, and let
$\mathcal{S}_j^{\mathrm{single,SQD}}$ be the final set
used by SQD with all $N_{\mathrm{tot}}$ raw shots
taken from $C_j$. These sets include the configurations
retained after recovery.

The expected omitted ground-state probabilities
appearing in the theorem are
\begin{equation}
\begin{aligned}
    M_{\mathrm{pool}}^{\mathrm{SQD}}
    &:= \mathbb{E}\!\left[
        \sum_{|z\rangle\notin\mathcal{S}_p^{\mathrm{SQD}}}\mu_z
    \right], \\
    M_j^{\mathrm{single,SQD}}
    &:= \mathbb{E}\!\left[
        \sum_{|z\rangle\notin\mathcal{S}_j^{\mathrm{single,SQD}}}
        \mu_z
    \right].
\end{aligned}
\end{equation}
These expectations include both raw sampling and
any randomness in configuration recovery.

Lemma~\ref{lemma:energy-omitted-weight} applies to
each realized final configuration set. Taking
expectations and using the assumed SQD advantage
condition therefore gives
\begin{equation}
\begin{aligned}
    \mathbb{E}[E_p^{\mathrm{SQD}}-E_0]
    &\le W M_{\mathrm{pool}}^{\mathrm{SQD}} \\
    &< \Delta\min_{1\le j\le p}M_j^{\mathrm{single,SQD}} \\
    &\le \min_{1\le j\le p}
          \mathbb{E}[E_j^{\mathrm{single,SQD}}-E_0].
\end{aligned}
\end{equation}
Adding $E_0$ proves the claimed advantage.
The argument does not require independence among
recovered configurations and therefore also permits
recovery that depends on the complete sampled dataset.
\end{proof}

\section{Hamiltonian families satisfying the conditions of advantage theorems} \label{sec:hamiltonians-which-satisfy-condition-theorems}

\subsection{Star Hamiltonian family}

We prove Proposition~\ref{prop:star-pooling-advantage}.

\begin{proof}
\emph{Spectral bounds.}
The exchange term has full-space norm at most
$\sum_i t_i\le p$, and all on-site terms are
nonnegative. Every sector with $\hat Q\ne1$
therefore has energy at least $(p+1)-p=1$.

In the one-excitation sector, the hub diagonal
entry is zero, the leaf diagonal entries are
$d_1=D$ and $d_i=1$ for $i\ge2$, and the
hub--leaf off-diagonal entries are $-t_i$.
This matrix has a unique negative ground
eigenvalue $E_0=-x_p$.
Interlacing with its leaf principal submatrix
gives $E_1\ge1$. Also,
$x_p\le\|(t_1,\ldots,t_p)\|_2\le\sqrt p$.
Consequently, in either spectral convention,
\begin{equation}
\label{eqn:star-spectral-bounds}
\begin{aligned}
    \Delta&\ge1,\\
    W&\le(p+1)p^2+D+2p-1+\sqrt p
       \le8p^3.
\end{aligned}
\end{equation}

\emph{ADAPT trajectory.}
For $1\le j\le p$, let $x_j>0$ be the unique
solution of
\begin{equation}
\label{eqn:star-secular-equation}
    x_j=\sum_{i=1}^{j}\frac{t_i^2}{d_i+x_j}.
\end{equation}
The normalized ground state on the hub and
first $j$ leaves is
\begin{equation}
\label{eqn:star-states}
\begin{aligned}
    |\psi_j\rangle
      &=\alpha_j\left(
          |z_0\rangle+
          \sum_{i=1}^{j}
          \frac{t_i}{d_i+x_j}|z_i\rangle
        \right),\\
    \alpha_j^{-2}
      &=1+\sum_{i=1}^{j}
          \frac{t_i^2}{(d_i+x_j)^2}.
\end{aligned}
\end{equation}
Equation~\eqref{eqn:star-secular-equation}
implies $\alpha_j^2\ge1/2$,
$x_j\le\sqrt p$, and
$t_i/(d_i+x_j)<1$ for every visited leaf.
Thus the hub has the largest amplitude.

Gradients between two visited sites vanish
because this state is an eigenvector of the
corresponding principal submatrix. For an
unvisited leaf $\ell>j$ and a visited site $i$,
\begin{equation}
    \bigl|
      \langle\psi_j|[\H_n,A_{i\ell}]|\psi_j\rangle
     \bigr|
      =
      2t_\ell\alpha_j
      |\langle z_i|\psi_j\rangle|.
\end{equation}
The largest gradient therefore couples the
hub to the unvisited leaf with largest
$t_\ell$. The strictly decreasing couplings
select leaves $1,\ldots,p$ in that order.

The accumulated hub--leaf rotations span all
normalized real states on the visited
configurations. Exact global reoptimization
therefore gives Eqn.~\eqref{eqn:star-states}
at every depth, by induction, and
$|\psi_p\rangle=|g\rangle$.
The exact optimum does at least as well as
the safeguarded trial rotation in
Algorithm~\ref{alg:adapt}, so the safeguard
does not alter this trajectory.

For completeness, $\|A_{ik}\|=1$.
At depth $0\le j<p$, with $\alpha_0:=1$,
the residual norm is
\begin{equation}
    \bigl\|
       (\H_n-E_j^{\mathrm{circ}}I)|\psi_j\rangle
    \bigr\|^2
    =\alpha_j^2\sum_{\ell>j}t_\ell^2.
\end{equation}
Since $\alpha_j^2\ge1/2$, the squared largest
gradient is at least $4\kappa$ times this
expression for $\kappa=1/(2p)$.
The pool condition~\eqref{eqn:adapt-pool-condition}
thus holds. Moreover,
$E_{\mathrm{init}}=0<E_1$, and one may take
$\Lambda=8p^3$.

\emph{History sampling probabilities.}
Here $F_j=1$ and
$q_j(z_i)=|\langle z_i|\psi_j\rangle|^2$.
Set
\begin{equation}
\label{eqn:star-rare-weight}
    r:=\mu_{z_1}=q_p(z_1),\qquad
    \eta:=\frac{1}{20pD^2}.
\end{equation}
The preceding bounds give
\begin{equation}
\label{eqn:star-rare-weight-bounds}
    \frac{1}{8D^2}\le r\le\frac{1}{D^2}.
\end{equation}

To quantify oversampling of leaf $1$,
eliminate $\sum_{i=2}^{j}t_i^2$ using
Eqn.~\eqref{eqn:star-secular-equation}.
The squared leaf-to-hub norm ratio becomes
\begin{equation}
    \rho(x):=\frac{x}{1+x}
       +\frac{1-D}{(D+x)^2(1+x)}.
\end{equation}
This function increases with $x>0$, and
$x_j$ increases with $j$. Since
\[
    q_j(z_1)
    =\frac{1}{(1+\rho(x_j))(D+x_j)^2},
\]
$q_j(z_1)$ decreases with $j$ and is always
at least $r$.

At the first depth $x_1<1/D$, so
\begin{equation}
    q_1(z_1)\ge\frac{1}{D^2+4}
       \ge\frac{63}{64D^2}.
\end{equation}
At the final depth $t_2\ge1/2$ implies
$x_p>1/5$. As $D\ge16$,
\begin{equation}
    \rho(x_p)
    \ge\frac{x_p-1/D}{1+x_p}
    \ge\frac{11}{96}.
\end{equation}
Hence $\alpha_p^2\le96/107<9/10$ and
$r\le9/(10D^2)$. In particular,
\begin{equation}
\label{eqn:star-early-oversampling}
\begin{aligned}
    q_1(z_1)-r&\ge\frac{1}{20D^2},\\
    \frac1p\sum_{j=1}^{p}q_j(z_1)&\ge r+\eta.
\end{aligned}
\end{equation}

Each other leaf $i\ge2$, when first
introduced, satisfies
\begin{equation}
    q_i(z_i)
    =\frac{\alpha_i^2t_i^2}{(1+x_i)^2}
    \ge\frac{1}{32p},
\end{equation}
using $t_i\ge1/2$ and
$(1+\sqrt p)^2\le4p$. Thus, for every $i\ge2$,
\begin{equation}
\begin{aligned}
    \frac1p\sum_{j=1}^{p}q_j(z_i)
    &\ge\frac{1}{32p^2}\\
    &>\frac{1+1/(20p)}{D^2}
    \ge r+\eta.
\end{aligned}
\end{equation}
Every ground-state configuration outside
$\mathcal{S}_0$ therefore has mean history
hit probability at least $r+\eta$.

Using $1-u\le e^{-u}$ in
Eqn.~\eqref{eqn:pooled-omitted-weight} gives
\begin{equation}
\label{eqn:star-pooled-bound}
\begin{aligned}
    M_{\mathrm{pool}}
      &=\sum_{i=1}^{p}\mu_{z_i}
           \prod_{j=1}^{p}(1-q_j(z_i))^N\\
      &\le\exp[-N_{\mathrm{tot}}(r+\eta)].
\end{aligned}
\end{equation}

\emph{Comparison with every individual depth.}
Every depth $j<p$ entirely misses
$|z_p\rangle$, whose ground weight obeys
$\mu_{z_p}\ge1/(32p)\ge r$.
The final depth, sampled with all
$N_{\mathrm{tot}}$ shots, misses
$|z_1\rangle$ with probability
$(1-r)^{N_{\mathrm{tot}}}$.
Consequently,
\begin{equation}
\label{eqn:star-single-bound}
    \min_{1\le j\le p}M_j^{\mathrm{single}}
    \ge r(1-r)^{N_{\mathrm{tot}}}>0.
\end{equation}

For $r\le1/2$,
$-\log(1-r)\le r+r^2$.
Moreover, $r^2\le\eta/2$, since
$D^2=64p^2\ge40p$.
Combining
Eqns.~\eqref{eqn:star-spectral-bounds},
\eqref{eqn:star-rare-weight-bounds},
\eqref{eqn:star-pooled-bound}, and
\eqref{eqn:star-single-bound} yields
\begin{equation}
\begin{aligned}
    \frac{W M_{\mathrm{pool}}}
      {\Delta\min_j M_j^{\mathrm{single}}}
    &\le\frac{8p^3}{r}
       e^{-N_{\mathrm{tot}}(\eta-r^2)}\\
    &\le4096p^5
       \exp\!\left[
          -\frac{N_{\mathrm{tot}}}{2560p^3}
       \right]\\
    &\le\frac12,
\end{aligned}
\end{equation}
where the last inequality follows from
Eqn.~\eqref{eqn:star-shot-budget}.
This proves
Eqn.~\eqref{eqn:star-advantage-certificate},
and therefore the strict condition
\eqref{eqn:adapt-qsci-advantage-condition}.

Finally,
Eqn.~\eqref{eqn:energy-omitted-weight-bounds}
gives
\begin{equation}
\begin{aligned}
    \mathbb{E}[E_p-E_0]
    &\le W M_{\mathrm{pool}}\\
    &\le\tfrac12\Delta
       \min_jM_j^{\mathrm{single}}\\
    &\le\tfrac12\min_j
       \mathbb{E}[E_j^{\mathrm{single}}-E_0],
\end{aligned}
\end{equation}
as claimed. Both policies use the same
protected hub and the same total shot budget
$N_{\mathrm{tot}}=O(n^3\log n)$.
\end{proof}

\subsection{Weakly coupled hydrogen molecules} \label{sec:proof-h2-pooling-advantage}

We prove Proposition~\ref{prop:h2-pooling-advantage}.

\begin{proof}
Fix $m\ge2$ and $p=m$, and write
\begin{equation}
\label{eqn:h2-reference-hamiltonian}
    \H^{(0)}:=\sum_{r=1}^{m}h_2^{(r)}(d_s).
\end{equation}
We first establish a strict advantage for $\H^{(0)}$
and then show that it persists for sufficiently small $V_m$.

\emph{One-molecule parameters and spectral bounds.}
In the basis $\{|B^2\rangle,|A^2\rangle\}$, write the
isolated-molecule ground-state block as
\begin{equation}
\label{eqn:h2-local-block}
    h_{\mathrm{pair}}
    =\begin{pmatrix}E_B&J\\J&E_A\end{pmatrix},
    \qquad
    \delta:=\frac{E_A-E_B}{2},
    \quad
    \Omega:=\sqrt{\delta^2+J^2}.
\end{equation}
Choose determinant phases so that $J>0$.
At the specified short bond, $\delta>0$ and
\begin{equation}
\label{eqn:h2-local-probability}
    \theta_g=\frac12\arctan(J/\delta),
    \qquad
    q:=\sin^2\theta_g
      =\frac{1-\delta/\Omega}{2}\in(0,1/2).
\end{equation}
For $d_s=1.3\,\text{\AA}$,
$\theta_g\simeq0.279334$, so the specified seed satisfies
\begin{equation}
\label{eqn:h2-seed-gradient}
    s:=\sin^2\theta_s>1/2,
    \qquad
    G_s:=2\Omega\sin[2(\theta_s-\theta_g)]>2\delta.
\end{equation}

Choose a chemical potential $\zeta$ such that
$|\eta(\theta_g)\rangle$ is the unique ground state of
$h_2-\zeta(\hat N_2-2I)$ on the full one-molecule
16-dimensional space. Such a choice exists at the
specified short bond and is checked using only the
isolated molecule. Let $\Delta_{\mathrm{loc}}>0$
and $w_{\mathrm{loc}}$ be the gap and spectral width
of this operator. The chemical-potential terms cancel
in the total $2m$-electron sector. Consequently,
\begin{equation}
\label{eqn:h2-reference-spectrum}
    \Delta_0\ge\Delta_{\mathrm{loc}},
    \qquad
    W_0\le m w_{\mathrm{loc}},
\end{equation}
and the reference ground state is
$|g^{(0)}\rangle=|\eta(\theta_g)\rangle^{\otimes m}$.
These bounds include charged and open-shell fragment
configurations in the full fixed-$(N_\alpha,N_\beta)$
sector.

\emph{ADAPT trajectory at zero coupling.}
For a single molecule, the energy above its ground
energy is $2\Omega\sin^2(\theta-\theta_g)$, and the
local pair-transfer gradient has magnitude
$|2\Omega\sin[2(\theta-\theta_g)]|$.
Initially, molecule $1$ has gradient $G_s$, while
every other molecule has gradient $2\delta$.
All remaining transfer gradients vanish: these
operators map the span of products of $|B^2\rangle$
and $|A^2\rangle$ into its orthogonal complement or
annihilate it, while $\H^{(0)}$ preserves it.
Equation~\eqref{eqn:h2-seed-gradient} therefore selects
molecule $1$ first. Its optimized angle is $\theta_g$.

Each later update selects one uncorrected molecule
and sets its angle to $\theta_g$. The local
pair-transfer generators commute across molecules,
so global reoptimization preserves the previously
corrected factors. Relabeling the other identical
molecules if necessary gives
\begin{equation}
\label{eqn:h2-reference-trajectory}
    |\psi_j^{(0)}\rangle
    =|\eta(\theta_g)\rangle^{\otimes j}
      \otimes|\eta(\pi/4)\rangle^{\otimes(m-j)},
    \quad 1\le j\le m.
\end{equation}
An exact global optimum does at least as well as
the safeguarded trial rotation in
Algorithm~\ref{alg:adapt}. Thus the safeguard does
not alter this trajectory.

\emph{Shot allocation.}
Label the paired configurations by $x\in\{0,1\}^m$,
with $x_r=1$ denoting $|A^2\rangle$ on molecule $r$,
and let $|z(x)\rangle$ be the corresponding occupation
bitstring. Their reference ground weights are
\begin{equation}
\label{eqn:h2-reference-weights}
    \mu_{z(x)}^{(0)}=q^{|x|}(1-q)^{m-|x|}.
\end{equation}
Put $u:=2^{-(m-1)}$. The reference sampling
probabilities are
\begin{equation}
\label{eqn:h2-reference-probabilities}
\begin{aligned}
    q_0^{(0)}(z(x))
       &=u\,s^{x_1}(1-s)^{1-x_1},\\
    q_j^{(0)}(z(x))
       &=2^{j-m}q^{r_j(x)}(1-q)^{j-r_j(x)},\\
    r_j(x)&:=\sum_{r=1}^{j}x_r,
       \qquad 1\le j\le m.
\end{aligned}
\end{equation}
Define
\begin{equation}
\label{eqn:h2-nohit-rates}
\begin{aligned}
    a_1&:=-\log(1-su),&
    a_0&:=-\log[1-(1-s)u],\\
    b_1&:=-\log(1-qu),&
    b_0&:=-\log[1-(1-q)u],
\end{aligned}
\end{equation}
and choose
\begin{equation}
\label{eqn:h2-allocation-fraction}
\begin{aligned}
    \lambda_m
       &:=\frac{b_0-b_1}{a_1-a_0+b_0-b_1},\\
    \gamma
       &:=\lambda_m a_1+(1-\lambda_m)b_1\\
       &=\lambda_m a_0+(1-\lambda_m)b_0,\\
    \beta&:=\max\{a_0,b_1\}.
\end{aligned}
\end{equation}
Since $s>1/2>q$, $0<\lambda_m<1$,
$a_1>b_1$, and $b_0>a_0$. The two expressions
for $\gamma$ therefore show that $\gamma>\beta$.
Allocate
\begin{equation}
\label{eqn:h2-explicit-shot-allocation}
\begin{aligned}
    N_0&:=\lfloor\lambda_m N_{\mathrm{tot}}+1/2\rfloor,\\
    N_1&:=N_{\mathrm{tot}}-N_0,
    \qquad N_j:=0\quad(2\le j\le m).
\end{aligned}
\end{equation}
Without rounding, every paired configuration has
pooled no-hit probability
$e^{-N_{\mathrm{tot}}\gamma}$.
Rounding changes its exponent by at most
$a_{\max}:=-\log(1-u)$, so
\begin{equation}
\label{eqn:h2-reference-pooled-bound}
    M_{\mathrm{pool}}^{(0)}
    \le e^{-N_{\mathrm{tot}}\gamma+a_{\max}}.
\end{equation}

Every depth $j\ge1$ samples the all-antibonding
configuration with probability $2^{j-m}q^j\le qu$;
its ground weight is $q^m$.
At depth $0$, the unprotected configuration
$x=(0,1,\ldots,1)$ has probability $(1-s)u$ and
ground weight $(1-q)q^{m-1}\ge q^m$. Hence
\begin{equation}
\label{eqn:h2-reference-single-bound}
    \min_{0\le j\le m}M_j^{\mathrm{single},(0)}
    \ge q^m e^{-N_{\mathrm{tot}}\beta}.
\end{equation}
It follows that
\begin{equation}
\label{eqn:h2-reference-ratio}
    \frac{W_0M_{\mathrm{pool}}^{(0)}}
      {\Delta_0\min_jM_j^{\mathrm{single},(0)}}
    \le
    \frac{m w_{\mathrm{loc}}}{\Delta_{\mathrm{loc}}q^m}
    e^{a_{\max}-N_{\mathrm{tot}}(\gamma-\beta)}.
\end{equation}
Choose
\begin{equation}
\label{eqn:h2-sufficient-shot-budget}
    N_{\mathrm{tot}}
    :=\left\lceil
       \frac{
          \log[2m w_{\mathrm{loc}}/
                    (\Delta_{\mathrm{loc}}q^m)]
          +a_{\max}}
       {\gamma-\beta}
       \right\rceil.
\end{equation}
Then Eqn.~\eqref{eqn:h2-reference-ratio} is at most
$1/2$. For fixed $q,s$, $\gamma/u\to1/2$ and
$\beta/u\to\max\{1-s,q\}<1/2$ as $m\to\infty$.
Thus $\gamma-\beta=\Theta(2^{-m})$, and the
sufficient budget is $O(2^m[m+\log m])$.

\emph{Finite coupling.}
Remove a scalar shift and write
$\H_m(d_\ell)=\H^{(0)}+V$ with
$\|V\|\le\epsilon$. Require
\begin{equation}
\label{eqn:h2-selection-radius}
    0\le\epsilon<
    \min\left\{
       \frac{G_s-2\delta}{4},
       \frac{\delta}{2},
       \frac{\Omega}{2},
       \frac{\Delta_{\mathrm{loc}}}{2},
       J
    \right\}.
\end{equation}
At a fixed state, every generator gradient changes
by at most $\|[V,A]\|\le2\epsilon$.
The first bound in
Eqn.~\eqref{eqn:h2-selection-radius} keeps molecule
$1$ first. After each global optimization, the
gradients of the appended local generators vanish.
Other nonlocal or single-transfer gradients are
at most $2\epsilon$, whereas an uncorrected local
pair has gradient at least $2\delta-2\epsilon$.
Thus $\epsilon<\delta/2$ keeps all $m$ selections
local, with each molecule selected once.
Their order may change.

At every depth, comparison with the reference
minimizer in the same product ansatz gives
\begin{equation}
    2\Omega\sum_{r\ \mathrm{corrected}}
        \sin^2(\theta_r-\theta_g)\le2\epsilon.
\end{equation}
Since $\epsilon<\Omega/2$, each corrected angle,
modulo $\pi$, lies within $\pi/4$ of $\theta_g$.
Stationarity gives
$|2\Omega\sin[2(\theta_r-\theta_g)]|\le2\epsilon$,
hence
\begin{equation}
\label{eqn:h2-corrected-probability-interval}
\begin{aligned}
    |\theta_r-\theta_g|
       &\le d\theta
          :=\frac12\arcsin(\epsilon/\Omega),\\
    q_-&:=\sin^2(\theta_g-d\theta),\\
    q_+&:=\sin^2(\theta_g+d\theta).
\end{aligned}
\end{equation}
The bounds $\epsilon<J$ and $\epsilon<\delta/2$
ensure $0<q_-\le q_+<1/2$.

Evaluate missing weights first using
$|g^{(0)}\rangle$ but the actual circuit sampling
probabilities. Put $b_m:=(1-q)-(1-q)^m$.
Grouping configurations by $x_1$ gives the pooled
upper bound
\begin{equation}
\label{eqn:h2-reference-pool-upper}
\begin{aligned}
    U:={}&q(1-su)^{N_0}(1-q_-u)^{N_1}\\
       &+b_m[1-(1-s)u]^{N_0}
              [1-(1-q_+)u]^{N_1}.
\end{aligned}
\end{equation}
At depth $j\ge1$, a configuration with $r$
antibonding corrected molecules has hit probability
at most $P_{jr}^+$, where
\begin{equation}
\begin{aligned}
    w_{jr}
       &:=\binom jr q^r(1-q)^{j-r}
          -\mathbf1_{\{r=0\}}(1-q)^m,\\
    P_{jr}^+
       &:=2^{j-m}q_+^r(1-q_-)^{j-r}.
\end{aligned}
\end{equation}
Here $w_{jr}$ is the total reference ground weight
of that group after removing the protected
all-bonding determinant. Therefore lower bounds
for the individual missing weights are
\begin{equation}
\label{eqn:h2-reference-single-lower}
\begin{aligned}
    L_0&:=q(1-su)^{N_{\mathrm{tot}}}
       +b_m[1-(1-s)u]^{N_{\mathrm{tot}}},\\
    L_j&:=\sum_{r=0}^{j}w_{jr}
                  (1-P_{jr}^+)^{N_{\mathrm{tot}}},
          \quad 1\le j\le m,\\
    L&:=\min_{0\le j\le m}L_j.
\end{aligned}
\end{equation}
These bounds hold for every order of the remaining
molecules.

Weyl's inequalities and the ground-state equation
imply
\begin{equation}
\label{eqn:h2-perturbed-spectrum-and-ground}
\begin{aligned}
    \Delta&\ge\Delta_{\mathrm{loc}}-2\epsilon,\\
    W&\le m w_{\mathrm{loc}}+2\epsilon,\\
    \sqrt{1-|\langle g^{(0)}|g\rangle|^2}
       &\le t:=
          \frac{\epsilon}
               {\Delta_{\mathrm{loc}}-\epsilon}.
\end{aligned}
\end{equation}
For the last bound, project the ground-state
equation onto the excited subspace of
$\H^{(0)}$; its restricted operator
$\H^{(0)}-E_0I$ is bounded below by
$\Delta_{\mathrm{loc}}-\epsilon$.

For a no-hit function $f(z)\in[0,1]$, set
$f=0$ on $\mathcal S_0$. Its omitted ground
weight is
$\|\operatorname{diag}(\sqrt f)|g\rangle\|^2$.
Writing
$|g\rangle=\cos\alpha|g^{(0)}\rangle
+\sin\alpha|e\rangle$, with $|e\rangle$
normalized and orthogonal to $|g^{(0)}\rangle$,
gives $\sin\alpha\le t$.
Since $\operatorname{diag}(\sqrt f)$ is a
contraction, triangle inequalities give
\begin{equation}
\label{eqn:h2-actual-missing-weight-bounds}
\begin{aligned}
    M_{\mathrm{pool}}
       &\le(\sqrt U+t)^2,\\
    \min_{0\le j\le m}M_j^{\mathrm{single}}
       &\ge[\sqrt{1-t^2}\sqrt L-t]_+^2,
\end{aligned}
\end{equation}
where $[x]_+:=\max\{x,0\}$.
This also accounts for true ground weight outside
the paired configurations. An explicit sufficient
finite-coupling condition is thus
\begin{equation}
\label{eqn:h2-sufficient-finite-coupling}
    \frac{
       (m w_{\mathrm{loc}}+2\epsilon)(\sqrt U+t)^2}
    {(\Delta_{\mathrm{loc}}-2\epsilon)
       [\sqrt{1-t^2}\sqrt L-t]_+^2}
    <1,
\end{equation}
with a positive denominator and
Eqn.~\eqref{eqn:h2-selection-radius} satisfied.

At $\epsilon=0$, $U$ and $L$ are the exact
reference missing weights. The budget in
Eqn.~\eqref{eqn:h2-sufficient-shot-budget}
makes the left-hand side of
Eqn.~\eqref{eqn:h2-sufficient-finite-coupling}
at most $1/2$. By continuity, there is an
$\epsilon_\star(m)>0$ for which the sufficient
conditions hold for every
$0\le\epsilon\le\epsilon_\star(m)$.

For fixed $m$, $\|V_m(d_\ell)\|\to0$ as
$d_\ell\to\infty$. Hence there is a finite
$d_\ell^\star(m)$ such that all
$d_\ell\ge d_\ell^\star(m)$ satisfy
Eqn.~\eqref{eqn:h2-advantage-certificate}.
Applying Theorem~\ref{thm:adapt-qsci-advantage}
to the archive $C_0,\ldots,C_p$, after shifting
its indices by one, gives
\begin{equation}
    \mathbb E[E_p]
    <\min_{0\le j\le p}
       \mathbb E[E_j^{\mathrm{single}}].
\end{equation}
This proves
Proposition~\ref{prop:h2-pooling-advantage}.
\end{proof}

\section{Proof of Proposition~\ref{prop:pooling-advantage-noise}} \label{sec:noisy-pooling-advantage-proof}

\begin{proof}[Proof of Proposition~\ref{prop:pooling-advantage-noise}]
By Lemma~\ref{lemma:energy-omitted-weight} (as in the proof of Theorem~\ref{thm:adapt-qsci-advantage} in Appendix~\ref{sec:advantage-proofs}), it suffices to show that
\begin{equation}
\label{eqn:depolarizing-proof-goal}
    W M_{\mathrm{pool}}^{\mathrm{ASQCI}} < \Delta M_p^{\mathrm{single, QSCI}}.
\end{equation}
The key idea is to factor the common uniform-noise survival probability $(1 - 2^{-n})^{pN}$ out of both $M_{\mathrm{pool}}^{\mathrm{ASQCI}}$ and $M_p^{\mathrm{single, QSCI}}$ so that it cancels when the two bounds are compared.

Under the global depolarizing channel~\eqref{eqn:depolarizing} on $n$ qubits ($d = 2^n$), a single raw shot from circuit $C_j$ returns a valid configuration $|z\rangle$ with probability
\begin{equation}
\label{eqn:depolarizing-sampling-probs}
    q_j(z) = f^j |\langle z|\psi_j\rangle|^2 + (1 - f^j) 2^{-n}.
\end{equation}

\emph{Existence and tail bounds.}
We first check that $p_\star$, $\beta_\star$, and $N^\star$ are well defined. Since $\mathcal{S}_0$ is nonempty and valid with $w_0 < 1$, Lemma~\ref{lemma:energy-omitted-weight} implies
\begin{equation}
    E(\mathcal{S}_0) - E_0 \ge \Delta(1 - w_0) > 0.
\end{equation}
By Lemma~\ref{lemma:adapt-circuit-convergence}, the circuit energy $E_j^{\mathrm{circ}}$ converges to $E_0$, so there exists a positive iteration $p_\star$ satisfying~\eqref{eqn:depolarizing-pstar-condition}. Writing $\delta_\star := E_{p_\star}^{\mathrm{circ}} - E_0$ and using $W \ge \Delta$, Eq.~\eqref{eqn:depolarizing-pstar-condition} gives
\begin{equation}
    \delta_\star
    < \frac{\Delta^2(1 - w_0)}{8W}
    \le \frac{\Delta(1 - w_0)}{8}
    < E(\mathcal{S}_0) - E_0.
\end{equation}
Hence $|\psi_{p_\star}\rangle$ cannot lie in $\operatorname{span}\mathcal{S}_0$, so $\mathcal{T}_\star \setminus \mathcal{S}_0$ is nonempty and $\beta_\star$ is strictly positive. Because $W \ge \Delta$, Eq.~\eqref{eqn:depolarizing-sufficient-shots} also gives $N^\star \ge 1$, and any shot count $N$ satisfying~\eqref{eqn:depolarizing-shot-condition} obeys
\begin{equation}
\label{eqn:depolarizing-exp-Nbeta}
    e^{-N\beta_\star} \le e^{-N^\star\beta_\star} \le \frac{\Delta}{8W}.
\end{equation}

Next, because the ADAPT generators preserve the symmetry sector, every configuration in $\mathcal{T}_\star$ is valid and $|\psi_{p_\star}\rangle$ lies in $\operatorname{span}\mathcal{T}_\star$. Applying the Rayleigh--Ritz principle and Lemma~\ref{lemma:energy-omitted-weight} to $\mathcal{T}_\star$ bounds the ground-state weight outside $\mathcal{T}_\star$:
\begin{equation}
\label{eqn:depolarizing-tail-outside-Tstar}
    \sum_{|z\rangle \notin \mathcal{T}_\star} \mu_z
    \le \frac{E(\mathcal{T}_\star) - E_0}{\Delta}
    \le \frac{\delta_\star}{\Delta}
    < \frac{\Delta(1 - w_0)}{8W}.
\end{equation}

\emph{Upper bound on $M_{\mathrm{pool}}^{\mathrm{ASQCI}}$.}
For any valid configuration $|z\rangle$ and any iteration $j$, we factor $(1 - 2^{-n})$ out of $1 - q_j(z)$ and apply the inequality $1 + x \le e^x$ (valid for all real $x$):
\begin{equation}
\begin{aligned}
    1 - q_j(z)
    &= (1 - 2^{-n})\!
       \left[
           1 - \frac{f^j\bigl(|\langle z|\psi_j\rangle|^2 - 2^{-n}\bigr)}{1 - 2^{-n}}
       \right] \\
    &\le (1 - 2^{-n})
         \exp\!\left(
             -\frac{f^j|\langle z|\psi_j\rangle|^2}{1 - 2^{-n}}
             + \frac{f^j 2^{-n}}{1 - 2^{-n}}
         \right) \\
    &\le (1 - 2^{-n})
         \exp\!\left(
             -f^j|\langle z|\psi_j\rangle|^2
             + \frac{f^j}{2^n - 1}
         \right),
\end{aligned}
\end{equation}
where the final step uses $(1 - 2^{-n})^{-1} > 1$ in the first term of the exponent. Taking the product over the $p$ iterations with $N$ shots each gives
\begin{equation}
\label{eqn:depolarizing-pooled-miss}
    \prod_{j=1}^{p}\bigl(1 - q_j(z)\bigr)^N
    \le 2(1 - 2^{-n})^{pN}
        \exp\!\left(
            -N\sum_{j=1}^{p} f^j|\langle z|\psi_j\rangle|^2
        \right),
\end{equation}
where we used the geometric sum $\sum_{j=1}^{p} f^j < f/(1 - f)$ together with the upper bound on $N$ in~\eqref{eqn:depolarizing-shot-condition} to bound
\begin{equation}
    \exp\!\left(\frac{N}{2^n - 1}\sum_{j=1}^{p} f^j\right)
    < \exp\!\left(\frac{Nf}{(1 - f)(2^n - 1)}\right)
    \le 2.
\end{equation}

We now substitute~\eqref{eqn:depolarizing-pooled-miss} into the definition~\eqref{eqn:pooled-omitted-weight} of $M_{\mathrm{pool}}^{\mathrm{ASQCI}}$ and split the sum into $\mathcal{T}_\star \setminus \mathcal{S}_0$ and the complement of $\mathcal{T}_\star$. For $|z\rangle \in \mathcal{T}_\star \setminus \mathcal{S}_0$, keeping only the $j = p_\star$ term (since $p \ge p_\star$) bounds the exponential in~\eqref{eqn:depolarizing-pooled-miss} by $e^{-N\beta_\star}$, and the weights sum to at most $1 - w_0$. For $|z\rangle \notin \mathcal{T}_\star$, the exponential is at most one. Using~\eqref{eqn:depolarizing-exp-Nbeta} and~\eqref{eqn:depolarizing-tail-outside-Tstar} therefore gives
\begin{equation}
\label{eqn:depolarizing-Mpool-bound}
\begin{aligned}
    M_{\mathrm{pool}}^{\mathrm{ASQCI}}
    &\le 2(1 - 2^{-n})^{pN}
         \left[
             (1 - w_0)e^{-N\beta_\star}
             + \sum_{|z\rangle \notin \mathcal{T}_\star} \mu_z
         \right] \\
    &< \frac{\Delta(1 - w_0)}{2W}(1 - 2^{-n})^{pN}.
\end{aligned}
\end{equation}

\emph{Lower bound on $M_p^{\mathrm{single, QSCI}}$.}
At the final depth $p$, since $|\langle z|\psi_p\rangle|^2 \le 1$, Eq.~\eqref{eqn:depolarizing-sampling-probs} implies
\begin{equation}
\begin{aligned}
    1 - q_p(z)
    &= 1 - f^p|\langle z|\psi_p\rangle|^2 - (1 - f^p)2^{-n} \\
    &\ge 1 - f^p - (1 - f^p)2^{-n} \\
    &= (1 - 2^{-n})(1 - f^p).
\end{aligned}
\end{equation}
Raising both sides to the power $pN$, applying Bernoulli's inequality $(1 - f^p)^{pN} \ge 1 - pNf^p$, and substituting into~\eqref{eqn:single-omitted-weight} yields
\begin{equation}
\label{eqn:depolarizing-Msingle-raw}
    M_p^{\mathrm{single, QSCI}}
    \ge (1 - w_0)(1 - 2^{-n})^{pN}(1 - pNf^p).
\end{equation}

To bound $pNf^p$, set $a := 1 - f$ so that $f^p \le e^{-ap}$, and let
\begin{equation}
    \hat{p} := \frac{2}{a}\ln\frac{4N}{a}.
\end{equation}
Since $N \ge 1$ and $a$ lies between zero and one, we have $4N/a > 4$, which implies $\hat{p} > 1/a$. Using $\ln x < x$ for positive $x$, we find
\begin{equation}
    \hat{p}\,e^{-a\hat{p}}
    = \frac{2}{a}\ln\!\left(\frac{4N}{a}\right)\cdot\frac{a^2}{16N^2}
    = \frac{a\ln(4N/a)}{8N^2}
    < \frac{1}{2N}.
\end{equation}
Because $p e^{-ap}$ decreases for $p > 1/a$, every integer $p \ge p_1 = \lceil \hat{p} \rceil$ satisfies $pNf^p \le N\hat{p}\,e^{-a\hat{p}} < 1/2$. Substituting this into~\eqref{eqn:depolarizing-Msingle-raw} gives
\begin{equation}
\label{eqn:depolarizing-Msingle-bound}
    M_p^{\mathrm{single, QSCI}}
    > \frac{1}{2}(1 - w_0)(1 - 2^{-n})^{pN}.
\end{equation}

\emph{Completing the proof.}
Comparing~\eqref{eqn:depolarizing-Mpool-bound} and~\eqref{eqn:depolarizing-Msingle-bound}, the common factor $(1 - 2^{-n})^{pN}$ cancels:
\begin{equation}
    W M_{\mathrm{pool}}^{\mathrm{ASQCI}}
    < \frac{1}{2}\Delta(1 - w_0)(1 - 2^{-n})^{pN}
    < \Delta M_p^{\mathrm{single, QSCI}}.
\end{equation}
This establishes~\eqref{eqn:depolarizing-proof-goal}. Applying Lemma~\ref{lemma:energy-omitted-weight} to ASQCI and to single-circuit QSCI on $C_p$ therefore gives
\begin{equation}
    \mathbb{E}[E_p^{\mathrm{ASQCI}} - E_0]
    \le W M_{\mathrm{pool}}^{\mathrm{ASQCI}}
    < \Delta M_p^{\mathrm{single, QSCI}}
    \le \mathbb{E}[E_p^{\mathrm{single, QSCI}} - E_0].
\end{equation}
Adding $E_0$ proves~\eqref{eqn:noise-energy-advantage}.

Finally, for the modified channel~\eqref{eqn:noise-model}, the sampling probabilities are $q_j(z) = f^j|\langle z|\psi_j\rangle|^2$. Setting $2^{-n}$ to zero throughout the proof removes the upper bound on $N$ in~\eqref{eqn:depolarizing-shot-condition} and replaces $(1 - 2^{-n})^{pN}$ by one, so~\eqref{eqn:noise-energy-advantage} holds for every $N \ge N^\star$ and $p \ge \max\{p_\star, p_1\}$.
\end{proof}

\section{Error ratio as a function of ADAPT depth} \label{sec:additional-numerics}

\begin{figure*}[p]
    \centering
    \includegraphics[width=0.95\textwidth]{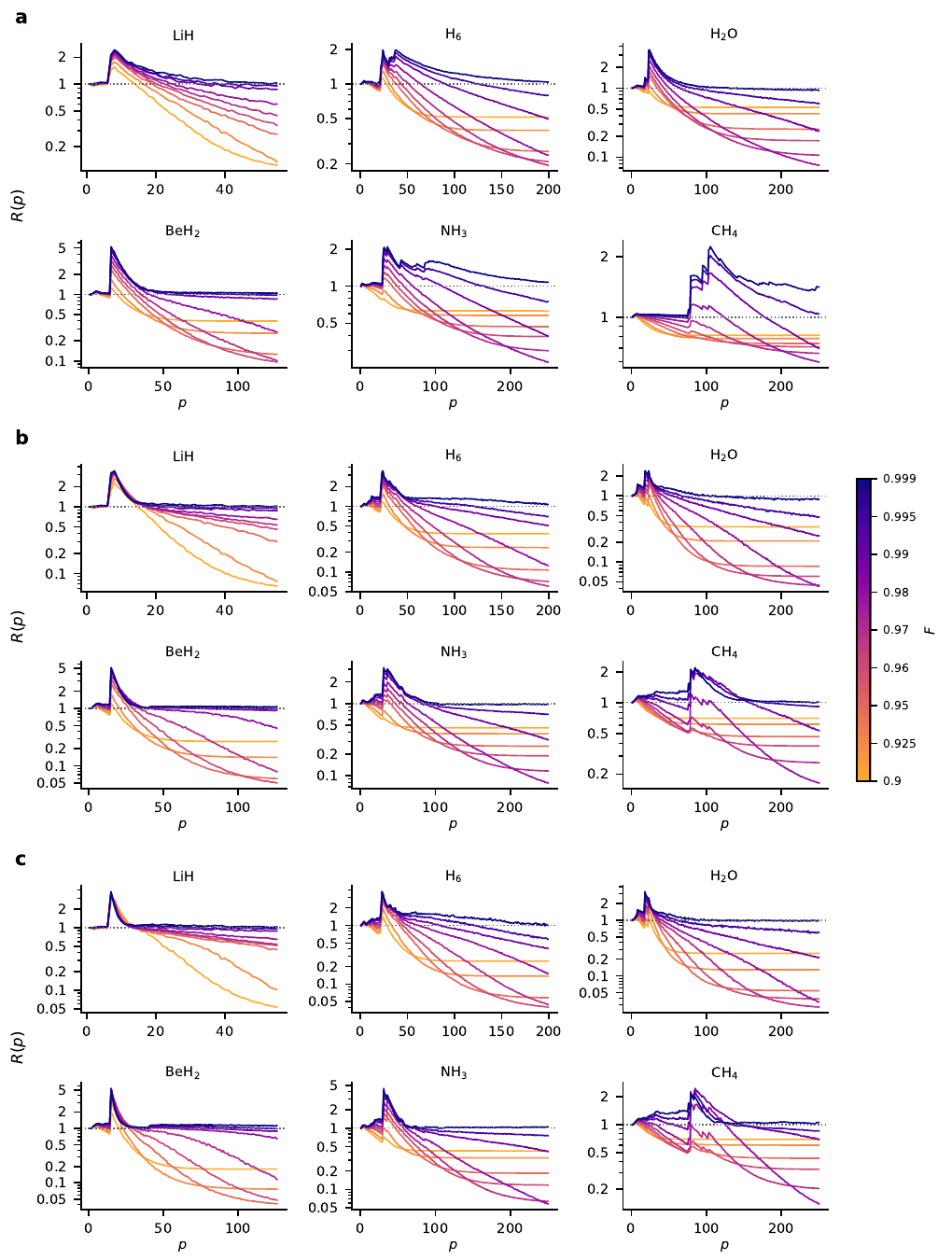}
    \caption{ASQCI to QSCI error ratio versus ADAPT iteration. Ratio of mean energy errors relative to FCI at equal total shot budget ($100p$), averaged over 2048 trials, for subspaces built from \textbf{a}, sampled determinants $\{(\alpha,\beta)\}$; \textbf{b}, $\alpha\times\beta$; and \textbf{c}, $(\alpha\cup\beta)^2$. Color indicates the per-layer noise $f$. The dotted line marks a ratio of 1; below it, ASQCI is more accurate.}
    \label{fig:molecules_supplement}
\end{figure*}

Figure~\ref{fig:molecules} summarizes each molecule and fidelity by a single crossover depth $p^*(f)$. Here we show the underlying quantity, the ratio of mean energy errors
\begin{equation}
    R(p) = \frac{\langle E_{\mathrm{ASQCI}}(p) - E_{\mathrm{FCI}} \rangle}
                {\langle E_{\mathrm{QSCI}}(p) - E_{\mathrm{FCI}} \rangle},
\end{equation}
where $\langle\cdot\rangle$ is the mean over 2048 trials and both methods use the same $100p$ shots. $R < 1$ means ASQCI is more accurate, and $p^*$ is the depth beyond which $R$ stays below 1. Figure~\ref{fig:molecules_supplement} shows $R(p)$ for each molecule and subspace construction, for $F \ge 0.9$.

Two features are common to all molecules explored. First, $R$ peaks sharply at small $p$. The peak occurs at an ADAPT iteration where the energy drops abruptly. At that step, configurations with small amplitude enter the state, and QSCI, which spends all $100p$ shots on that circuit, samples them more reliably than ASQCI, which spends only 100. Second, at low $F$ the curves become flat at large $p$. There the deepest circuits contribute almost no surviving samples, so neither subspace changes further with depth.  ADAPT-VQE is performed until the norm of the operator-pool gradient falls below $10^{-6}$ Ha or at most 250 iterations.

\end{document}